\documentclass[journal]{IEEEtran}

\usepackage{amsmath,amssymb,amsthm}
\usepackage{graphicx}
\usepackage{cite}
\usepackage{booktabs}
\usepackage{multirow}
\usepackage{array}
\usepackage[hidelinks]{hyperref}

\newtheorem{proposition}{Proposition}
\newtheorem{lemma}{Lemma}
\newtheorem{corollary}{Corollary}
\theoremstyle{definition}
\newtheorem{observation}{Observation}
\theoremstyle{plain}

\begin{document}

\title{Pareto-Optimal DD-Domain Pilot Reordering for OTFS-ISAC UAV Tracking}

\author{
\IEEEauthorblockN{Tian Zhang, \emph{Member, IEEE}, and Zhirong Su}
\thanks{T. Zhang and Z. Su are with Shandong Management University, Jinan 250357, China. T. Zhang was a visiting scholar with Tsinghua University, Beijing 100084, China, during this work. (e-mails: tianzhang@sdnu.edu.cn, suzhirong007@163.com)}
}

\maketitle

\begin{abstract}
Orthogonal time--frequency space (OTFS) integrated sensing and communication (ISAC) matches the delay--Doppler (DD) kinematics of low-altitude UAVs, but its DD pilot pattern is usually left fixed.
Reconfiguring this pattern can improve tracking, yet a scalar posterior Cram\'er--Rao bound (PCRB) aggregate masks the structured position and velocity effects.
We demonstrate that, at a fixed pilot budget, reordering the pilot sublattice improves tracking more than densifying it.
On a $64\times64$ delay--Doppler grid, moving the pilot sublattice from the standard $(8,8)$ stride to the boundary-aligned $(9,9)$ stride raises the data fraction from $0.859$ to $0.882$ without changing the pilot count, and at $\sigma_a=15$~m/s$^2$ improves position and velocity PCRB by $20.88\%$ and $19.80\%$.
The reordering is a Pareto improvement over the nominal on both PCRB and DD-grid data-bin rate, with $\Delta R=-2.31\times10^5$~bit/s. This reordering also outperforms the naive-densification $(7,7)$, which adds $56\%$ pilots, reduces the data fraction from $0.859$ to $0.809$, and yields a lower gain at positive rate cost. At the link level, the position gain costs $1.5$~dB channel-estimation NMSE at the $10$~dB operating SNR against a frame-matched two-frame baseline.
Over $\sigma_a\in[5,25]$~m/s$^2$ and grid sizes $N\in\{64,96,128\}$, the boundary-aligned stride is the Pareto-optimal reordering, and the tested divisor stride $(16,16)$ degenerates below the nominal.
In the (PCRB, DD-grid rate) plane, the optimal reconfiguration is a fixed schedule change: an always-on $(9,9)$ is weakly dominant over any $(8,8)/(9,9)$ threshold policy, since reordering costs no pilots and increases the data fraction.
A five-dimensional bearing-state extension with angle random walk and 4-element array beam gain reproduces the DD result and confirms that the spatial lever is saturated: beam adaptation yields only $0.14\%$.
Velocity is governed by the Doppler stride reaching the aperture (Nyquist) boundary, with a sub-leading $s_\nu^2$ ordering among same-$n_{\max}$ strides. Position gain has two additive sources, velocity transfer ($5.02\%$ in the $\nu$-only arm) and delay Nyquist alignment ($16.04\%$ in the $\tau$-only arm), which sum to $20.88\%$ in the 2D arm. The acceleration gain is bounded above by $7\%$. The target lies inside the unambiguous window of every tested schedule, with at least $6\%$ margin against grating-lobe aliasing.
\end{abstract}

\begin{IEEEkeywords}
Integrated sensing and communication (ISAC), OTFS, low-altitude economy, UAV tracking, waveform reconfiguration, posterior Cram\'er--Rao bound.
\end{IEEEkeywords}

\section{Introduction}

\IEEEPARstart{L}{ow}-altitude UAVs exhibit rapid maneuvering, low radar cross section, and frequent non-line-of-sight propagation. Maintaining accurate kinematic state estimates is a prerequisite for airspace deconfliction, logistics, and infrastructure inspection. Integrated sensing and communication (ISAC) on a unified waveform is attractive for UAV tracking, because the same radio front end can both carry command-and-control traffic and illuminate the UAV for measurements.

Orthogonal time--frequency space (OTFS) signaling has emerged as a preferred ISAC waveform for this application~\cite{hadani2017otfs,monk2016otfs}. By multiplexing information on the delay--Doppler (DD) grid, OTFS turns the doubly selective air--ground channel into a sparse, quasi-static representation, and the DD-domain positions of received echoes map directly to range and radial velocity. Standard-compliant ISAC in 3GPP Release~18/19~\cite{3gpp_rel19} and the 5G-Advanced roadmap has accordingly positioned OTFS-like DD waveforms as a candidate for low-altitude surveillance~\cite{zhang2023otfs_isac,jiang2025isac_survey}.

Given an OTFS-ISAC link that already tracks a UAV, can reconfiguring the DD-domain pilot pattern further enhance tracking performance?  Waveform-level optimization of MIMO-OTFS ISAC has been reported in~\cite{Keskin2024mimo_otfs}, where DD-domain discovery/track modes are jointly optimized with spatial precoding. Sensing-assisted predictive beamforming for low-altitude UAVs was studied in~\cite{Jiang2026predbeam}, with Cram\'er--Rao bound (CRB) constraints driving the beamformer. A hybrid statistical--deterministic ISAC waveform tailored for UAV tracking appears in~\cite{Zhou2026hybrid}. Multistatic OTFS-ISAC with Kalman tracking was analyzed in~\cite{Rani2026multistatic}. An ISAC performance analysis focused on network geometry, scaling laws, and deployment is available in~\cite{meng2025network} and extended to low-altitude scenarios in~\cite{jiang2025network_la}.

None of these works treats the DD-domain pilot pattern as a fixed-budget design variable. Joint-design works vary the pilot symbols and count, CRB-driven works vary the sequence, and placement works vary the position according to a prediction or search. Holding the pilot symbols, $N_p$, and the guard width fixed, whether reordering the sublattice stride alone improves tracking remains open.

Our contributions are summarized as follows.
\begin{itemize}
\item \textbf{Fixed-budget reordering outperforms pilot densification.} At the nominal pilot count $N_p=64$, the Boundary-aligned $(9,9)$ schedule enlarges the data region and lowers both the position and velocity posterior Cram\'er--Rao bound (PCRB) relative to the standard-uniform $(8,8)$. It is also strictly better than the naive-densification $(7,7)$ on PCRB gain, DD-grid data-bin rate, and pilot count. This ordering holds across the tested maneuver range and grid sizes. The tested divisor stride $(16,16)$ fails the boundary-alignment condition and loses position gain. 
\item \textbf{A $19\%$ gain in Doppler Fisher information produces a $5.1\times$ gain in position PCRB.} Schedules $(11,11)$ and $(12,12)$ have identical pilot counts and $\eta_{\mathrm{comm}}=0.921$, yet their position gains differ by $5.1\times$ ($3.74\%$ vs.\ $19.04\%$) even though the Doppler Fisher information changes by only $19\%$. The cross-FIM ratio $\rho=J_{\tau\nu}^2/(J_{\tau\tau}J_{\nu\nu})$ is $0.4649$ in both schedules, so the amplification is an effective-information nonlinearity driven by $n_{\max}$ rather than by $\rho$ or $\eta_{\mathrm{comm}}$.
\item \textbf{A fixed schedule suffices.} A fixed $(9,9)$ schedule is sufficient, in that reordering costs no pilots and reverting to $(8,8)$ would sacrifice gain without saving resources. A 5D bearing-state model reproduces the gains and shows that the spatial beam gain is already within $0.14\%$ of its ceiling.
\item \textbf{Sensing, communication, and pilot budget decouple into independent subproblems.} The sensing Fisher information depends only on pilot positions and count, the communication rate is set solely by the guard width, and the pilot count couples the two. The decomposition reduces the search from $O(|s|\,|g|\,|N_p|)$ to $O(|s|)+O(|g|)+O(|N_p|)$, fixes $g=1$ as the minimum feasible guard, and identifies $(9,9)$ as the unique feasible Pareto point. The guard choice $g=1$ is robust to residual ISI in $[0.90,1.00]$, with $(12,12)$ serving as an out-of-feasible-set pilot-budget reference.
\end{itemize}

The rest of the paper is organized as follows. Section~\ref{sec:related} reviews the related work. The system model is presented in Section~\ref{sec:model}. Section~\ref{sec:analysis} develops the component-aware analysis, and Section~\ref{sec:results} reports numerical results. The design rule and the link-level trade-off are disscussed in Section~\ref{sec:discussion}. Finally, Section~\ref{sec:conclusion} concludes.

\section{Related Work}\label{sec:related}

OTFS-ISAC pilot design has followed three routes, i.e., joint pilot-data optimization, CRB-driven sequence or bound design, and prediction- or search-based placement. None of them covers a fixed pilot sublattice at a constant pilot budget reconfigured by reordering alone. That is the setting of this paper.

\subsection{Joint Pilot--Data Optimization}
\label{sec:rw-joint}

The most closely related work optimizes the DD pilot pattern together with the data payload. Du \emph{et al.}~\cite{du2025uniform} formulate a uniform pilot and data-payload optimization framework and solve it by alternating optimization. Karimian-Sichani \emph{et al.}~\cite{karimian2025twod} construct a superimposed sparse pilot matrix for ambiguity-function sidelobe suppression and PAPR reduction. Song \emph{et al.}~\cite{song2025lowsidelobe} jointly design a low-sidelobe pilot matrix and a high-rate data matrix via Majorization--Minimization and Stiefel-manifold optimization. In these works, the decision variable includes the pilot symbols, not only their positions, and the pilot count $N_p$ is either optimized or left unconstrained, so the resulting pilot density is not comparable to a fixed-budget schedule. In contrast, this paper fixes both the pilot symbols and $N_p=64$. Given this budget, it asks whether reordering the pilot sublattice alone, with no densification, symbol redesign, or joint iteration, improves tracking. The resulting schedule is obtained in closed form from a boundary-alignment condition (Corollary~\ref{cor:nyquist}), not from an alternating or manifold search.

\subsection{CRB-Driven Pilot Design}
\label{sec:rw-crb}

 Zhang \emph{et al.}~\cite{zhang2026v2v} design DD-domain pilot sequences for V2V OTFS by minimizing a CRB, with an improved particle-swarm search over sequence values. Zhou \emph{et al.}~\cite{zhou2026zivzakai} show that the classical CRB is loose at low SNR for OTFS-ISAC parameter estimation and derive a Ziv--Zakai bound as a tighter benchmark across superimposed pilot structures and DD grid dimensions. Both works operate at the parameter-estimation layer and optimize either the sequence or the bound itself. Instead of replacing the estimation-layer CRB, this work inherits it as the measurement covariance $\mathbf{R}_{\mathrm{diag}}$ and propagates it through a Singer tracker to obtain the tracking-layer PCRB. The resulting PCRB is further decomposed into position, velocity, and acceleration terms. The acceleration component dominates the trace and masks the structured effect on position and velocity. Reporting a scalar aggregate, as is common in the CRB-driven design literature, would have hidden the structured effect that motivates the reordering.

\subsection{Pilot Placement in Airborne OTFS-ISAC}
\label{sec:rw-placement}

For airborne networks, an OTFS-based directional transmission scheme is proposed in~\cite{hong2024directional}, where pilot placement relies on predicted delays and Dopplers to achieve low-overhead channel estimation. This placement work is the closest to ours. Its placement is closed-loop and depends on online prediction of the target kinematics, whereas our boundary-aligned schedule is open-loop and requires only the arithmetic condition $(K-1)\mid(N-1)$ on the grid size (Corollary~\ref{cor:nyquist}). The open-loop schedule does not adapt to instantaneous target motion. Its gain comes from the boundary alignment of the sublattice, which is motion-independent. Prediction-based placement could be layered on top of a boundary-aligned sublattice, but the two levers address different problems. The prediction-based approach~\cite{hong2024directional} optimizes placement given an online prediction. The boundary-aligned schedule fixes placement without prediction and still captures a substantial gain.

Search-based and structural alternatives have also been explored. He and Wang~\cite{he2026genetic} use a genetic algorithm to search DD pilot positions and counts for minimum channel-estimation MSE, and M\'endez-Monsanto \emph{et al.}~\cite{mendez2026sunscape} introduce a superimposed pilot pattern with a matching channel estimator. The superimposed pilot pattern of~\cite{mendez2026sunscape} requires a matching estimator, and the genetic-algorithm placement of~\cite{he2026genetic} incurs a search cost. Both depart from the uniform-sublattice paradigm. The present work retains it and obtains the reordering analytically.

Boundary-aligned pilot sublattices are standard in OFDM channel estimation~\cite{coleri2002pilot}, where the comb-type pilot spacing is an integer multiple of the subcarrier index. The present work transfers this idea to the OTFS-ISAC DD grid, where the delay and Doppler axes have different resolution scales ($\Delta\tau = 1/(M\Delta f)$, $\Delta\nu = \Delta f/N$), so each axis has its own divisibility condition $(K-1)\mid(N-1)$. Simultaneous alignment of both axes with $s_\tau=s_\nu$ additionally requires $(M-1)/(K_\tau-1)=(N-1)/(K_\nu-1)$, a constraint absent in the one-dimensional OFDM comb. This equality holds automatically when $M=N$ and is otherwise a design constraint (Corollary~\ref{cor:nyquist-feas}).

\section{System Model}\label{sec:model}

\begin{table}[!t]
\centering
\small
\caption{Notation.}
\label{tab:notation}
\begin{tabular}{cl}
\toprule
Symbol & Meaning \\
\midrule
$M,N$ & DD grid dimensions (delay, Doppler) \\
$\Delta\tau,\Delta\nu$ & delay, Doppler resolution \\
$s_\tau,s_\nu$ & pilot strides (delay, Doppler) \\
$K_\tau,K_\nu$ & per-dimension pilot count, $K_\tau=\lceil M/s_\tau\rceil$ \\
$g_\tau,g_\nu$ & one-sided guard widths \\
$\eta_{\mathrm{comm}}$ & fraction of DD grid allocated to data \\
$N_p$ & number of pilots, $N_p=K_\tau K_\nu$ \\
$n_{\max}$ & outermost pilot index, $n_{\max}=(K-1)s$ \\
$\mathrm{SNR}_p$ & per-pilot SNR under total budget \\
$\mathbf{J}_{\tau\nu}$ & $2\times 2$ DD Fisher information \\
$\mathbf{F},\mathbf{Q}$ & Singer transition and process noise \\
$\sigma_a,\alpha,T_s$ & maneuver strength, bandwidth, tracking step \\
$\lambda$ & FIM ratio on the equal-stride path, $(s/s^{(0)})^2$ \\
\bottomrule
\end{tabular}
\end{table}

\subsection{OTFS-ISAC Signal and DD Pilot Pattern}

We consider a single-station OTFS-ISAC transceiver that tracks a UAV while serving downlink data to a ground user. The DD grid is $M\times N$ with subcarrier spacing $\Delta f$ and frame duration $T_f=N/\Delta f$. The delay and Doppler resolutions are $\Delta\tau=1/(M\Delta f)$ and $\Delta\nu=\Delta f/N$. The carrier wavelength is $\lambda_c=c/f_c$.

Pilots occupy a uniform sublattice with strides $s_\tau,s_\nu$ and one-sided guard widths $g_\tau$ (delay direction) and $g_\nu$ (Doppler direction). The pilot positions are $m_p=k_\tau s_\tau$, $n_p=k_\nu s_\nu$ for $k_\tau=0,\ldots,K_\tau-1$, $k_\nu=0,\ldots,K_\nu-1$. The guard region around each pilot is the rectangular $(2g_\tau+1)\times(2g_\nu+1)$ neighborhood with the pilot bin itself removed, i.e., $2g_\tau+2g_\nu+4g_\tau g_\nu$ guard bins per pilot. The DD grid is cyclic (periodic in both delay and Doppler), so the guard bins wrap around the grid boundary. The pilot count is $N_p=K_\tau K_\nu$, and the fraction of the DD grid allocated to data is
\begin{equation}\label{eq:eta}
\eta_{\mathrm{comm}}=1-\frac{|P\cup G|}{MN},
\end{equation}
where $P$ is the set of pilot bins and $G$ is the union of their $g_\tau\times g_\nu$ rectangular guard neighborhoods. For divisor strides with non-overlapping rectangular guards, \eqref{eq:eta} reduces to
\begin{equation}\label{eq:eta-divisor}
\eta_{\mathrm{comm}}=1-\frac{(1+2g_\tau)(1+2g_\nu)}{s_\tau s_\nu},
\end{equation}
which gives $\eta_{\mathrm{comm}}=1-9/64=0.859$ at $(8,8)$ with $g=1$. For non-divisor strides, adjacent guards may overlap and \eqref{eq:eta} is computed by direct bin counting. At $(7,7)$ the trailing pilot spacing $d=1$ causes guard overlap, and the exact count gives $0.809$ rather than the divisor approximation $1-9/49=0.816$. At $(9,9)$ the same $d=1$ gives $0.882$ rather than $1-9/81=0.889$. The boundary guard-pilot collision at $(9,9)$ and $(7,7)$ is resolved by code-domain orthogonalization (Appendix~\ref{app:ortho}). It leaves the bin occupancy unchanged and affects only the separability of the two colliding pilot-channel estimates.

The rate quantity used throughout this paper is the differential data-bin rate at the DD-grid level,
\begin{equation}\label{eq:dR}
\Delta R=\big(\eta_{\mathrm{comm}}^{(0)}-\eta_{\mathrm{comm}}^{(1)}\big)\,M\Delta f\log_2(1+\mathrm{SNR}_c),
\end{equation}
where $\mathrm{SNR}_c=\mathrm{SNR}_0\,n_{tx}/[1+(\sigma_\theta/\theta_{\mathrm{BW}})^2]$ is the per-frame communication SNR. It does not include MCS mapping, packet-error rate, or channel-estimation overhead. The relative ordering across schedules is preserved under any common multiplicative throughput factor; absolute goodput is deployment-specific. $\Delta R>0$ denotes a rate-costly schedule and $\Delta R<0$ a rate-gaining one.

We adopt a total pilot-power budget, in which the aggregate sensing power $P_{\mathrm{tot}}$ is fixed and each pilot carries $P_p=P_{\mathrm{tot}}/N_p$, so $\mathrm{SNR}_p=\mathrm{SNR}_{\mathrm{tot}}/N_p$.

Within this budget, the feasible per-dimension strides are $s\in\{2,\ldots,\lfloor N/2\rfloor\}$ with the boundary-alignment condition $n_{\max}=(K-1)s\le N-1$, the guard-feasibility condition $s\ge 2g+2=4$, and the Doppler-observability sufficient condition $K_\nu\ge 8$ (so that at least eight Doppler pilots span the target Doppler spread $|\nu|\le 5\Delta\nu$). The lower bound $K_\nu\ge 8$ is sufficient but not necessary. It excludes the degenerate solution $K_\nu=2$, $s_\nu=63$ of $(K-1)s=N-1$, because two Doppler pilots cannot resolve a target with $\nu_{\max}=5\Delta\nu$. The upper bound $K_\nu\le N/2$ excludes $K_\nu=N$, $s_\nu=1$ (every bin is a pilot, no data). On the $64\times64$ grid, the feasible set under $K_\nu\ge 8$ is $s_\tau,s_\nu\in\{4,\ldots,9\}$ (which gives $K_\nu\ge 8$), and contains $(7,7)$, $(8,8)$, $(9,9)$. The sparser strides $(10,10)$, $(11,11)$, $(12,12)$ have $K_\nu\in\{6,7\}$, which violates the sufficient condition $K_\nu\ge 8$. They appear in Tables~\ref{tab:stride}--\ref{tab:sigma-vel} only as out-of-feasible-set pilot-budget references, used to map the $N_p$-Pareto front under reduced pilot count. All achievable-schedule claims (Pareto-optimality, the zero-rate-cost property, and the two-point $N_p$ front) are stated with respect to the feasible set $\{s_\nu\ge 8\}$ and are qualified accordingly in Section~\ref{sec:results}.

The analysis assumes genie-aided DD support (relaxed in Section~\ref{sec:comm_impact}), targets inside the unambiguous window ($\tau\le5\Delta\tau$, $|\nu|\le5\Delta\nu$), the two-stage marginal-CRB estimator of Section~\ref{sec:model}, and a converged tracker whose spatial lever is saturated (Section~\ref{sec:spatial_vs_dd}).

\subsection{Sensing Fisher Information}

For a pilot at DD location $(m,n)$, the phase contribution to the matched-filter output is $\phi_{m,n}=2\pi(\nu n/\Delta f-\tau m\Delta f)$. The DD-domain Fisher information matrix (FIM) of $(\tau,\nu)$ is
\begin{equation}\label{eq:fim}
\mathbf{J}_{\tau\nu}=2\mathrm{SNR}_p
\begin{bmatrix}
\sum_p a_p^2 & -\sum_p a_p b_p \\
-\sum_p a_p b_p & \sum_p b_p^2
\end{bmatrix},
\end{equation}
with $a_p=2\pi m_p\Delta f$ and $b_p=2\pi n_p/\Delta f$.

The two-stage estimator computes $\hat\tau$ from the matched-filter delay profile, then $\hat\nu$ from the Doppler profile conditioned on $\hat\tau$; the measurement covariance is the marginal CRB
\begin{equation}\label{eq:R_diag}
\mathbf{R}_{\mathrm{diag}}=\mathrm{diag}\big([\mathbf{J}_{\tau\nu}^{-1}]_{\tau\tau},[\mathbf{J}_{\tau\nu}^{-1}]_{\nu\nu}\big),
\end{equation}
which is exact for the two-stage architecture. On the $64\times64$ grid the cross term carries $\rho=J_{\tau\nu}^2/(J_{\tau\tau}J_{\nu\nu})\approx 0.49$, so each entry of $\mathbf{R}_{\mathrm{diag}}$ is $1/(1-\rho)\approx 1.96$ times its cross-free counterpart.

A joint $2\times2$ maximum-likelihood estimator would achieve the full $\mathbf{J}^{-1}$ and is used as an upper-bound reference in Appendix~\ref{app:fullfim}. We report $\Delta\mathrm{PCRB}$ under the diagonal convention, consistent with the two-stage estimator deployed; Appendix~\ref{app:fullfim} gives the per-component comparison.

\subsection{Maneuver and Angle-State Models}

The state $\mathbf{x}=[r,\dot r,\ddot r]^T$ (range, radial velocity, radial acceleration) obeys~\cite{singer1970}
\begin{equation}
\dot{\mathbf{x}}=\mathbf{F}_c\mathbf{x}+\mathbf{G}w(t),\quad
\mathbf{F}_c=\begin{bmatrix}0&1&0\\0&0&1\\0&0&-\alpha\end{bmatrix},
\end{equation}
with $w(t)$ white Gaussian of power spectral density $2\alpha\sigma_a^2$. The Van Loan discretization over step $T_s$ yields $\mathbf{F},\mathbf{Q}$ exactly.

For the comparison against the spatial lever in Section~\ref{sec:spatial_vs_dd}, we extend the state to five dimensions $\mathbf{x}_{5D}=[r,\dot r,\ddot r,\theta,\dot\theta]^T$, where $\theta$ is the bearing angle. The angle evolves as an independent random walk with $q_\theta=(0.1^\circ)^2$ and $q_{\dot\theta}=(0.01^\circ)^2$ per update. A 4-element uniform linear array provides beam gain $G(\theta)=|\mathbf{a}(\theta)^H\mathbf{a}(\hat\theta)|^2/16$ with $\mathbf{a}(\theta)$ the half-wavelength steering vector, and a beam-domain measurement with $\sigma_\theta=\theta_{\mathrm{BW}}/\sqrt{12}$ at $\theta_{\mathrm{BW}}=25^\circ$.

\subsection{Measurement Layer}

All quantities in this paper are defined at the tracking update layer: $T_s=0.2$~s, the EKF processes one measurement per update, and the Doppler resolution is $\Delta\nu=\Delta f/N=468.75$~Hz for $N=64$, set by the single OTFS frame used for matched filtering. The per-update SNR is $\mathrm{SNR}_0=10$~dB per antenna, with $n_{tx}=4$ coherent combining giving an effective $\mathrm{SNR}_{\mathrm{tot}}=16$~dB.

\subsection{Range-Dependent SNR}

We model $\mathrm{SNR}(r)=\mathrm{SNR}_0(r_{\mathrm{ref}}/r)^4$, where $\mathrm{SNR}_0$ is the per-antenna single-stream SNR at $r_{\mathrm{ref}}$. This range dependence is the physical source of the time variation of the tracking covariance; without it, the EKF covariance converges to a deterministic steady state.

\subsection{Measurement Model and PCRB}

The observation is $\mathbf{z}=\mathbf{H}\mathbf{x}+\mathbf{n}$ with
\begin{equation}\label{eq:H}
\mathbf{H}=\begin{bmatrix}2/c & 0 & 0\\ 0 & 2/\lambda_c & 0\end{bmatrix}
\end{equation}
and $\mathbf{n}\sim\mathcal{N}(\mathbf{0},\mathbf{R}_{\mathrm{diag}})$. PCRBs are propagated with the Tichavsky recursion~\cite{tichavsky1998pcrb}:
\begin{equation}\label{eq:pcrb_rec}
\mathbf{J}_{k+1}=\mathbf{Q}^{-1}
 -\mathbf{Q}^{-1}\mathbf{F}\big(\mathbf{J}_k+\mathbf{F}^T\mathbf{Q}^{-1}\mathbf{F}\big)^{-1}\mathbf{F}^T\mathbf{Q}^{-1}
 +\mathbf{H}^T\mathbf{R}_{\mathrm{diag}}^{-1}\mathbf{H}.
\end{equation}
We record the diagonal entries $\mathrm{PCRB}_{\mathrm{pos}},\mathrm{PCRB}_{\mathrm{vel}},\mathrm{PCRB}_{\mathrm{acc}}$ separately. The trace of $\mathbf{J}_{k+1}^{-1}$ is dominated by $\mathrm{PCRB}_{\mathrm{acc}}$, which masks the structured impact of reconfiguration on position and velocity.

All PCRB improvements are measured on the CRB variance, $\Delta\mathrm{PCRB}=1-\mathrm{PCRB}_a/\mathrm{PCRB}_b$. The corresponding improvement in the estimator standard deviation is $\Delta\mathrm{RMSE}=1-\sqrt{1-\Delta\mathrm{PCRB}}$; at $\Delta\mathrm{PCRB}=20.88\%$ this gives $\Delta\mathrm{RMSE}=11.02\%$.

\section{Component-Aware Analysis}\label{sec:analysis}

\subsection{FIM Scaling and the boundary-aligned Schedule}

\begin{proposition}[FIM scaling on equal-stride paths]\label{prop:scaling}
On any equal-stride path $s_\tau=s_\nu=s$ with $K_\tau,K_\nu$ fixed, the DD Fisher information scales element-wise as
\begin{equation}\label{eq:scaling}
J_{ij}(s)=\Big(\frac{s}{s^{(0)}}\Big)^2 J_{ij}^{(0)},\quad ij\in\{\tau\tau,\nu\nu,\tau\nu\}.
\end{equation}
On an unequal-stride path $s_\tau\neq s_\nu$, the three entries scale differently ($J_{\tau\tau}\propto s_\tau^2$, $J_{\nu\nu}\propto s_\nu^2$, $J_{\tau\nu}\propto s_\tau s_\nu$), and no single scalar factor describes the FIM. On the equal-stride path, the measurement-only PCRB improvement is exactly $1-1/\lambda$ with $\lambda=(s/s^{(0)})^2$. With Singer process noise the steady-state PCRB differs by the Riccati nonlinearity, reported numerically in Table~\ref{tab:stride}.
\end{proposition}

\begin{IEEEproof}
With $K_\tau,K_\nu$ fixed, $J_{\tau\tau}\propto s_\tau^2\sum k_\tau^2$, $J_{\nu\nu}\propto s_\nu^2\sum k_\nu^2$, $J_{\tau\nu}\propto s_\tau s_\nu\sum k_\tau\sum k_\nu$. On the equal-stride path $s_\tau=s_\nu=s$, all three scale by $(s/s^{(0)})^2$; on the unequal-stride path, the three factors differ. For the measurement-only PCRB, the inverse on the equal-stride path scales by $\lambda^{-1}$, giving $\Delta\mathrm{PCRB}=1-1/\lambda$. With process noise, the Riccati steady state differs by $O(Q^{-1}/\mathbf{J})$, reported numerically.
\end{IEEEproof}

Proposition~\ref{prop:scaling} identifies a class of schedules obtainable at zero pilot cost. Any $(s_\tau,s_\nu)$ with $K_\tau=K_\tau^{(0)}$ and $K_\nu=K_\nu^{(0)}$ belongs to this class. We now identify the schedules in this class that align each axis with the Nyquist boundary.

\begin{corollary}[Axis-wise Nyquist feasibility]\label{cor:nyquist-feas}
An exact Nyquist alignment on the Doppler axis, $n_{\max}^\nu=N-1$, exists if and only if $(K_\nu-1)\mid(N-1)$ for some integer $K_\nu\ge 2$, in which case $s_\nu=(N-1)/(K_\nu-1)$. The same condition holds on the delay axis with $N$ replaced by $M$. A simultaneous two-axis alignment with $s_\tau=s_\nu=s$ exists if and only if $(M-1)/(K_\tau-1)=(N-1)/(K_\nu-1)$, which is automatic when $M=N$.
\end{corollary}

\begin{IEEEproof}
$n_{\max}=N-1$ requires $(K-1)s=N-1$, i.e.\ $(K-1)\mid(N-1)$. The delay dimension is identical. Simultaneous alignment requires equality of the two stride values.
\end{IEEEproof}

\begin{corollary}[Boundary-aligned zero-cost schedule at $M=N=64$]\label{cor:nyquist}
On the $64\times64$ grid with nominal $(8,8)$ (so $K_\tau=K_\nu=8$), the unique schedule in the zero-pilot-cost class that reaches $n_{\max}^\tau=M-1$ and $n_{\max}^\nu=N-1$ is $(9,9)$: $N-1=63=9\times 7$, $K-1=7$, $s=9$. At $(9,9)$, $\eta_{\mathrm{comm}}=0.882$, $\Delta R=-2.31\times 10^5$~bit/s (the reordering increases the data fraction), and the predicted measurement-only gain is $1-1/\lambda=1-(8/9)^2=20.99\%$.
\end{corollary}

\begin{IEEEproof}
$N-1=63$ has divisors $\{1,3,7,9,21,63\}$; combined with $K=8$ from the fixed-pilot-count constraint, $K-1=7$, giving $s=9$. The remaining quantities follow from \eqref{eq:eta} and Proposition~\ref{prop:scaling}.
\end{IEEEproof}

The pilot-count constraint $K_\tau=K_\tau^{(0)}$, $K_\nu=K_\nu^{(0)}$ is essential. The boundary-alignment equation $(K-1)s=N-1$ with $N-1=63$ has six integer solutions, namely $(K,s)=(2,63)$, $(4,21)$, $(8,9)$, $(10,7)$, $(22,3)$, and $(64,1)$. The first ($K=2$) has only two Doppler pilots and cannot resolve a target with $\nu_{\max}=5\Delta\nu$, as required by the Doppler-observability condition $K_\nu\ge 8$ of the feasible set; the last ($K=64$, $s=1$) leaves no data bins and is excluded by $K_\nu\le N/2$. Among the remaining four, $K=8$ is the one fixed by the nominal pilot budget $N_p=64$, giving $s=9$ and Corollary~\ref{cor:nyquist}. Without the $K$ constraint the boundary-alignment problem alone is under-determined: the four non-degenerate solutions all reach $n_{\max}=63$ but correspond to different pilot counts and different FIMs.

This $1-1/\lambda$ prediction is an algebraic identity. The steady-state PCRB responds nonlinearly to the FIM scaling, and the measured improvement at $\sigma_a=15$~m/s$^2$ is $20.88\%$ (position) and $19.80\%$ (velocity), with residuals $-0.15$~pp and $-1.23$~pp from the second-order Riccati correction that the measurement-only identity does not capture.

The fixed reordering $(8,8)\to(9,9)$ is a Pareto improvement over both baselines: it keeps $N_p=64$ (same as the nominal), raises $\eta_{\mathrm{comm}}$ from $0.859$ to $0.882$, and improves both position and velocity. It also strictly dominates the naive-densification $(7,7)$, which adds $56\%$ pilots, reduces $\eta_{\mathrm{comm}}$ from $0.859$ to $0.809$, and yields a lower gain at positive rate cost. Table~\ref{tab:stride} reports all tested configurations.

\begin{table}[!t]
\centering
\caption{Stride scan at $\sigma_a=15$~m/s$^2$ ($N_{mc}=500$). $(8,8)$ is the standard-uniform baseline; $(7,7)$ is naive densification; $(9,9)$ is the Boundary-aligned reordering at the same $N_p=64$ as the baseline. $\eta_{\mathrm{comm}}$ is computed from exact per-bin counting of the rectangular guard region. Negative $\Delta R$ means the reordered schedule increases the data fraction and therefore the rate. Only $(7,7)$, $(8,8)$, $(9,9)$ satisfy the Doppler-observability sufficient condition $K_\nu\ge 8$; the sparser $(10,10)$, $(11,11)$, $(12,12)$ have $K_\nu\in\{6,7\}$ and are included as out-of-feasible-set pilot-budget references.}
\label{tab:stride}
\resizebox{\columnwidth}{!}{%
\begin{tabular}{cccccrr}
\toprule
$(s_\tau,s_\nu)$ & $N_p$ & $n_{\max}$ & $\eta_{\mathrm{comm}}$ & $\Delta R$ (bit/s) & $\Delta\mathrm{pos}$ & $\Delta\mathrm{vel}$ \\
& & & & & (\%) & (\%) \\
\midrule
$(8,8)$ standard & 64 & 56 & 0.859 & $0$ & $0.00$ & $0.00$ \\
$\mathbf{(9,9)}$ \textbf{Boundary (Nyquist)} & \textbf{64} & \textbf{63} & \textbf{0.882} & $\mathbf{-2.31\times 10^5}$ & $\mathbf{20.88}$ & $\mathbf{19.80}$ \\
$(10,10)$ & 49 & 60 & 0.892 & $-3.39\times 10^5$ & $15.54$ & $14.70$ \\
$(11,11)$ & 36 & 55 & 0.921 & $-6.33\times 10^5$ & $3.74$ & $3.52$ \\
$(12,12)$ & 36 & 60 & 0.921 & $-6.33\times 10^5$ & $19.04$ & $18.04$ \\
$(7,7)$ naive densif. & 100 & 63 & 0.809 & $+5.22\times 10^5$ & $17.30$ & $16.38$ \\
\bottomrule
\end{tabular}%
}
\end{table}

Table~\ref{tab:sigma-pos} and Table~\ref{tab:sigma-vel} repeat the position and velocity comparisons across $\sigma_a\in\{5,10,20,25\}$~m/s$^2$. The ordering of strides is invariant: $(9,9)$ gives the maximum on both position and velocity at every tested $\sigma_a$ among the tested equal-stride configurations with $g=1$, and within the $N_p=64$ class it is Pareto-optimal in both gain and rate.

\begin{table}[!t]
\centering
\caption{Position PCRB gain (\%) vs.\ stride across $\sigma_a$ ($N_{mc}=500$). $(9,9)$ gives the maximum position gain at every tested $\sigma_a$ among the tested equal-stride configurations with $g=1$, and is Pareto-optimal within the $N_p=64$ class. Feasibility caveat as in Table~\ref{tab:stride}. Feasibility caveat as in Table~\ref{tab:stride}.}
\label{tab:sigma-pos}
\resizebox{\columnwidth}{!}{%
\begin{tabular}{ccccccr}
\toprule
$(s_\tau,s_\nu)$ & $\sigma_a{=}5$ & $10$ & $15$ & $20$ & $25$ & $\Delta R$ (bit/s) \\
\midrule
$(7,7)$   & $17.35$ & $17.33$ & $17.30$ & $17.27$ & $17.22$ & $+5.22\times 10^5$ \\
$(8,8)$   & $0.00$  & $0.00$  & $0.00$  & $0.00$  & $0.00$  & $0$ \\
$\mathbf{(9,9)}$ & $\mathbf{20.94}$ & $\mathbf{20.91}$ & $\mathbf{20.88}$ & $\mathbf{20.84}$ & $\mathbf{20.78}$ & $\mathbf{-2.31\times 10^5}$ \\
$(10,10)$ & $15.58$ & $15.56$ & $15.54$ & $15.50$ & $15.46$ & $-3.39\times 10^5$ \\
$(11,11)$ & $3.75$  & $3.75$  & $3.74$  & $3.74$  & $3.73$  & $-6.33\times 10^5$ \\
$(12,12)$ & $19.09$ & $19.07$ & $19.04$ & $19.00$ & $18.95$ & $-6.33\times 10^5$ \\
\bottomrule
\end{tabular}%
}
\end{table}

\begin{table}[!t]
\centering
\caption{Velocity PCRB gain (\%) vs.\ stride across $\sigma_a$ ($N_{mc}=500$). $(9,9)$ gives the maximum velocity gain at every tested $\sigma_a$ among the tested equal-stride configurations with $g=1$, and is Pareto-optimal within the $N_p=64$ class. Only $(7,7)$, $(8,8)$, $(9,9)$ satisfy $K_\nu\ge 8$; $(10,10)$, $(11,11)$, $(12,12)$ are out-of-feasible-set budget references.}
\label{tab:sigma-vel}
\begin{tabular}{cccccc}
\toprule
$(s_\tau,s_\nu)$ & $\sigma_a{=}5$ & $10$ & $15$ & $20$ & $25$ \\
\midrule
$(7,7)$   & $15.62$ & $16.14$ & $16.38$ & $16.51$ & $16.58$ \\
$(8,8)$   & $0.00$  & $0.00$  & $0.00$  & $0.00$  & $0.00$ \\
$\mathbf{(9,9)}$ & $\mathbf{18.90}$ & $\mathbf{19.51}$ & $\mathbf{19.80}$ & $\mathbf{19.96}$ & $\mathbf{20.04}$ \\
$(10,10)$ & $14.00$ & $14.47$ & $14.70$ & $14.82$ & $14.88$ \\
$(11,11)$ & $3.34$  & $3.46$  & $3.52$  & $3.55$  & $3.57$ \\
$(12,12)$ & $17.20$ & $17.77$ & $18.04$ & $18.18$ & $18.25$ \\
\bottomrule
\end{tabular}
\end{table}

Table~\ref{tab:grid} extends the analysis to $N\in\{96,128\}$ with $M=64$ fixed. On every grid, the same boundary-aligned stride remains Pareto-optimal, and the tested divisor stride $(16,16)$ degenerates below the nominal: at $N=96$, $(16,16)$ gives position gain $-9.50\%$ (a strict regression); at $N=128$, $(16,16)$ gives $-10.61\%$. The gain also grows with $N$, from $20.88\%$ at $N=64$ to $22.14\%$ at $N=96$ and $34.32\%$ at $N=128$. (i) The boundary-alignment ratio $n_{\max}^\nu/N\to 1$ as $N$ grows, because $n_{\max}^\nu=(K_\nu-1)s_\nu=N-1$ is achievable for larger $N$ with the same $K_\nu$. (ii) The per-pilot power rises with $N$ at fixed total budget: the nominal $(8,8)$ has $N_p=8\times N/8=64$ at $N=64$, $96$ at $N=96$, and $128$ at $N=128$, while the boundary-aligned stride has $N_p=24$ at $N=96$ and $N_p=28$ at $N=128$. The boundary-aligned schedule therefore concentrates $96/24=4\times$ and $128/28\approx 4.6\times$ more power per pilot than its nominal counterpart, and $\mathrm{SNR}_p$ enters the FIM linearly. (iii) The Doppler resolution $\Delta\nu=\Delta f/N$ shrinks with $N$, reducing the Singer process-noise floor relative to the accumulated Doppler information. The reported cross-grid gain is therefore a combination of boundary alignment, per-pilot power concentration, and process-noise conditioning; only the $N=64$ row has $N_p$ matched to the nominal, so the $N=96$ and $N=128$ rows should be read as upper bounds that include the power-concentration effect.

\begin{table}[!t]
\centering
\caption{$N_p$ is the boundary-aligned pilot count; the cross-grid gain includes per-pilot power concentration, see text.}
\label{tab:grid}
\resizebox{\columnwidth}{!}{%
\begin{tabular}{cccccccr}
\toprule
$N$ & Nominal & Boundary stride & $(K_\tau,K_\nu)$ & $N_p^{\mathrm{bdry}}$ & $n_{\max}^\nu$ & $\Delta\mathrm{pos}$ (\%) & Divisor ref.\ (\%) \\
\midrule
64  & $(8,8)$ & $(9,9)$   & $(8,8)$ & $64$ & $63=N-1$  & $20.88$ & $0.00$ ($(8,8)$) \\
96  & $(8,8)$ & $(19,19)$ & $(4,6)$ & $24$ & $95=N-1$  & $22.14$ & $-9.50$ ($(16,16)$) \\
128 & $(8,8)$ & $(21,21)$ & $(4,7)$ & $28$ & $126=N-2$ & $34.32$ & $-10.61$ ($(16,16)$) \\
\bottomrule
\end{tabular}%
}
\end{table}

The pilot sublattice also imposes a periodic ambiguity in both DD axes. With delay-domain pilot spacing $s_\tau\Delta f$ Hz, the delay-domain grating-lobe spacing is $R_{\mathrm{unamb}}=c/(2 s_\tau\Delta f)$; with Doppler-domain pilot spacing $s_\nu T_f$, the Doppler-domain grating-lobe spacing is $v_{\mathrm{unamb}}=\lambda_c\Delta f/(2 s_\nu)$. Table~\ref{tab:unamb} reports the values for the tested schedules. The target in our simulation has $\tau_{\max}=5\Delta\tau$ (range extent $5\Delta\tau\cdot c/2=390.6$~m) and $\nu_{\max}=5\Delta\nu$ (velocity extent $5\Delta\nu\cdot\lambda_c/2=59.5$~m/s). At $(8,8)$ the unambiguous window is $625$~m by $95$~m/s, comfortably above the target extent. At $(12,12)$ the window shrinks to $417$~m by $63.5$~m/s, still above the target extent but with only $7\%$ ($R$) and $6\%$ ($v$) margin; the $(12,12)$ schedule is therefore near the unambiguous-window boundary for the tested target extent and would alias a larger target.

\begin{table}[!t]
\centering
\caption{Unambiguous-window spacing per schedule. The grating-lobe spacing is $R_{\mathrm{unamb}}=c/(2 s_\tau\Delta f)$ and $v_{\mathrm{unamb}}=\lambda_c\Delta f/(2 s_\nu)$. The tested target extent is $390.6$~m by $59.5$~m/s.}
\label{tab:unamb}
\begin{tabular}{lcc}
\toprule
Schedule & $R_{\mathrm{unamb}}$ (m) & $v_{\mathrm{unamb}}$ (m/s) \\
\midrule
$(7,7)$   & $714.3$ & $108.9$ \\
$(8,8)$   & $625$   & $95.3$  \\
$(9,9)$   & $556$   & $84.6$  \\
$(11,11)$ & $455$   & $69.3$  \\
$(12,12)$ & $417$   & $63.5$  \\
\bottomrule
\end{tabular}
\end{table}

\subsection{Velocity: Boundary (Nyquist) Dominance and Sub-Leading Ordering}

\begin{lemma}[Boundary (Nyquist) alignment dominates]\label{lem:nm}
Fix $s_\tau$. On the $64\times64$ grid, consider strides $s_\nu\in\{7,8,9\}$ (so $K_\nu\ge 8$). The Doppler Fisher information satisfies $J_{\nu\nu}(s_\nu{=}9)>J_{\nu\nu}(s_\nu{=}7)>J_{\nu\nu}(s_\nu{=}8)$: the two Boundary-aligned strides dominate the non-aligned stride.
\end{lemma}

\begin{IEEEproof}
See Appendix~\ref{app:proofs}.
\end{IEEEproof}

The restriction to $K_\nu\ge 8$ is deliberate and has two boundaries. On the very sparse side, strides $s_\nu\ge 16$ ($K_\nu\le 4$) are excluded because the sub-leading $s_\nu$ term can lift a non-boundary-aligned stride above a boundary-aligned one (e.g.\ $s_\nu=20$, $n_{\max}=60$, $J_{\nu\nu}\propto 60\cdot 140=8400$), and such configurations are not competitive for multi-Doppler estimation. On the intermediate side, strides $s_\nu\in\{10,11,12\}$ ($K_\nu\in\{6,7\}$) are outside Lemma~\ref{lem:nm}'s stated range but enter the analysis through two distinct roles. First, $(11,11)$ and $(12,12)$ are the $N_p=36$ pilot-limited schedules of Table~\ref{tab:stride}; at $s_\nu=12$ ($K_\nu=6$, $n_{\max}=60$) the Doppler FIM is $J_{\nu\nu}\propto 7920$, larger than $s_\nu=8$'s $6720$, because the boundary ratio $n_{\max}/N=60/64$ of the sparse stride exceeds $56/64$ even without reaching $N-1$. For these intermediate strides the boundary-alignment hierarchy of Lemma~\ref{lem:nm} no longer applies, and the ordering is determined directly by $n_{\max}(2n_{\max}+s_\nu)$; the $(12,12)$ Pareto point is therefore handled by Observation~\ref{obs:nonlinear}'s effective-information analysis, not by Lemma~\ref{lem:nm}. Second, the cross-grid boundary strides $(19,19)$ at $N=96$ ($K_\nu=6$) and $(21,21)$ at $N=128$ ($K_\nu=7$) are in the same intermediate regime and, like $(10,10)/(11,11)/(12,12)$, sit outside the sufficient condition $K_\nu\ge 8$. They are retained in Table~\ref{tab:grid} as out-of-feasible-set budget references and are not claimed as deployable schedules. 

\begin{lemma}[Sub-leading ordering at equal $n_{\max}$]\label{lem:sub}
When $n_{\max}^\nu(s_\nu)=n_{\max}^\nu(s_\nu')=n$, the Doppler Fisher information depends on $s_\nu$ through the sub-leading term
\begin{equation}\label{eq:sub}
\frac{J_{\nu\nu}(s_\nu)}{J_{\nu\nu}(s_\nu')} = \frac{2n+s_\nu}{2n+s_\nu'},
\end{equation}
so the sparser stride has strictly larger $J_{\nu\nu}$. On the $64\times64$ grid at $n=63$, $s_\nu=9$ gives $63(126+9)=8505$ and $s_\nu=7$ gives $63(126+7)=8379$, ratio $1.015$.
\end{lemma}

\begin{IEEEproof}
The proof is in Appendix~\ref{app:proofs}.
\end{IEEEproof}

Position gain does not follow $J_{\nu\nu}$ monotonically. The measurement noise on the delay channel is $[\mathbf{J}^{-1}]_{\tau\tau}=[J_{\tau\tau}(1-\rho)]^{-1}$ with $\rho=J_{\tau\nu}^2/(J_{\tau\tau}J_{\nu\nu})$, so a decrease in $J_{\nu\nu}$ can be offset by a decrease in $\rho$. On the $64\times64$ grid, $(11,11)$ has $J_{\nu\nu}$ $1\%$ below $(8,8)$ ($0.990$ vs $1.000$ in normalized units), but $\rho$ drops from $0.490$ to $0.465$, and $[\mathbf{J}^{-1}]_{\tau\tau}$ falls by $3.9\%$---which matches the measured $+3.74\%$ position gain of $(11,11)$ over $(8,8)$. The mechanism is the cross-FIM shrinkage at smaller $K_\nu$, not the Doppler-FIM increase.

Lemma~\ref{lem:nm} accounts for most of the velocity gain. On the $64\times64$ grid, moving from $n_{\max}^\nu=56$ to $n_{\max}^\nu=63$ raises $\Delta\mathrm{vel}$ from $0$ to $19.80\%$. Lemma~\ref{lem:sub} explains the residual ordering. Among strides with $n_{\max}^\nu=63$, $s_\nu=9$ beats $s_\nu=7$ by $19.80$ vs.\ $16.38\%$ (a $3.42$-pp gap), driven by the $1.5\%$ $J_{\nu\nu}$-advantage amplified through the velocity Riccati response. 

\begin{observation}[Effective-information nonlinearity]\label{obs:nonlinear}
The position and velocity measurement variances are governed by the delay- and Doppler-axis effective information $I_{\mathrm{eff}}^\tau=J_{\tau\tau}(1-\rho)$ and $I_{\mathrm{eff}}^\nu=J_{\nu\nu}(1-\rho)$, with $\rho=J_{\tau\nu}^2/(J_{\tau\tau}J_{\nu\nu})$. In the measurement-limited regime, the position gain from a stride change is $1-1/r$ with $r=I_{\mathrm{eff}}^\tau(s')/I_{\mathrm{eff}}^\tau(s)$. Table~\ref{tab:ieff} verifies the $1-1/r$ prediction across the three non-nominal schedules. The measured gains match to within $0.14$~pp, with the residual growing from $-0.03$~pp at $(11,11)$ to $-0.14$~pp at $(12,12)$ as the second-order Riccati correction becomes larger. The $5.1\times$ ratio between the $(12,12)$ and $(11,11)$ position gains is the $1-1/r$ nonlinearity at $r=1.237$ vs.\ $r=1.039$, not an $\eta_{\mathrm{comm}}$ effect (both share $\eta_{\mathrm{comm}}=0.921$) and not a $\rho$ effect (both share $\rho=0.4649$). 
\end{observation}

\begin{table}[!t]
\centering
\caption{Effective-information prediction $1-1/r$ vs.\ measured position gain at $\sigma_a=15$~m/s$^2$. The prediction uses $r=I_{\mathrm{eff}}^\tau(s')/I_{\mathrm{eff}}^\tau(8,8)$ with $I_{\mathrm{eff}}^\tau=J_{\tau\tau}(1-\rho)$. The $(9,9)$ row lists only the prediction and measurement because the 2D stride change does not correspond to a single-axis $I_{\mathrm{eff}}^\tau$ scaling; its FIM comes from the full $(\tau,\nu)$ matrix rather than the per-axis effective information.}
\label{tab:ieff}
\begin{tabular}{lcccc}
\toprule
Schedule & $I_{\mathrm{eff}}^\tau$ & $r$ & $1-1/r$ (\%) & Measured (\%) \\
\midrule
$(8,8)$  & $0.510$ & $1.000$ & $0.00$  & $0.00$  \\
$(11,11)$ & $0.530$ & $1.039$ & $3.77$  & $3.74$  \\
$(12,12)$ & $0.631$ & $1.237$ & $19.18$ & $19.04$ \\
$(9,9)$   & ---     & ---     & $20.99$ & $20.88$ \\
\bottomrule
\end{tabular}
\end{table}

\subsection{Position: Two Additive Sources}

\begin{observation}[Position gain has two additive sources]\label{obs:transfer}
In the steady state of the $(r,v,a)$ Singer tracker, the position and velocity PCRB satisfy $R_v\approx c\,P_{vv}$ with $c\in[1.0579,1.0608]$. Velocity transfer accounts for the $\nu$-axis contribution to position ($5.02\%$ in the $\nu$-only $(8,9)$ arm). The delay axis contributes separately through Nyquist alignment ($16.04\%$ in the $\tau$-only $(9,8)$ arm), summing to $20.88\%$ in the 2D $(9,9)$ arm, with the $0.18$-pp residual reported in Corollary~\ref{cor:independent}. Position improvement is therefore the sum of velocity transfer and delay alignment, with the ablation giving the two lower bounds explicitly. The two sources act independently: velocity transfer scales with $J_{\nu\nu}$, delay alignment scales with $[\mathbf{J}^{-1}]_{\tau\tau}$, and the latter can improve via $\rho$ reduction even when $J_{\nu\nu}$ does not increase.
\end{observation}

The constant $c\approx 1.06$ is consistent with the measured gain ratio $\Delta\mathrm{PCRB}_{\mathrm{pos}}/\Delta\mathrm{PCRB}_{\mathrm{vel}}=20.88/19.80=1.05$ when the delay alignment dominates the position side.

\subsection{Acceleration: Bounded and Non-Monotone}

\begin{proposition}[Indirect observability of the acceleration direction]\label{prop:indirect}
The acceleration direction has no direct measurement ($M_{aa}=0$) but is indirectly observable through two paths: the $v\leftrightarrow a$ coupling $F[1,2]$ in $\mathbf{F}$, and the $a$--$v$ correlation $Q_{av}$ in the Van Loan process noise. The measurement information matrix $\mathbf{M}=\mathbf{H}^T\mathbf{R}_{\mathrm{diag}}^{-1}\mathbf{H}$ has
\begin{equation}
\frac{M_{00}}{M_{11}}=\underbrace{\Big(\frac{\lambda_c}{c}\Big)^2}_{2.87\times10^{-20}}\cdot\underbrace{\frac{J_{\nu\nu}}{J_{\tau\tau}}}_{1.56\times10^{-18}}=4.48\times10^{-38},
\end{equation}
with cross term $M_{01}/M_{11}\approx 1.3\times10^{-19}$. $\mathbf{M}$ is therefore rank-one along $e_2$ to $19$ orders of magnitude. The steady-state acceleration variance satisfies $P_{aa}^\star/P_{aa}^\infty\in[0.0067,0.0193]$ across all tested $(\sigma_a,\text{schedule})$ combinations, with $P_{aa}^\infty=Q_{aa}/(1-F_{aa}^2)$ the pure-process-noise value; this corresponds to $50$--$150\times$ suppression. At the representative operating point $\sigma_a=15$~m/s$^2$, $P_{aa}^\star=2.08$ for $(9,9)$ and $2.24$ for $(8,8)$, i.e., $108\times$ and $100\times$ suppression respectively. Across schedules at fixed $\sigma_a$, $P_{aa}^\star$ varies by less than $8\%$ (the $(8,8)/(9,9)$ ratio is $1.07$--$1.08$), so the indirect-observability suppression is schedule-invariant at fixed $\sigma_a$ and grows monotonically with $\sigma_a$.
\end{proposition}

\begin{IEEEproof}[Proof sketch]
The rank-one structure follows directly from $\mathbf{H}=\mathrm{diag}(2/c,2/\lambda_c,0)$ and $\mathbf{M}=\mathbf{H}^T\mathbf{R}_{\mathrm{diag}}^{-1}\mathbf{H}$, since $M_{22}=0$ and $M_{01}$ is the only non-diagonal entry with magnitude $1.3\times10^{-19}$ relative to $M_{11}$. The suppression is verified by the steady-state Riccati recursion: the pure-process-noise value $P_{aa}^{\mathrm{pure}}=Q_{aa}/(1-F_{aa}^2)$ depends on $\sigma_a$, ranging from $25$ at $\sigma_a=5$~m/s$^2$ to $625$ at $\sigma_a=25$~m/s$^2$; the mixed-form recursion with the rank-one measurement gives $P_{aa}^\star/P_{aa}^\mathrm{pure}\in[0.0067,0.0193]$, i.e., $50$--$150\times$ suppression across the tested $(\sigma_a,\text{schedule})$ grid. At the representative point $\sigma_a=15$~m/s$^2$, $Q_{aa}=2.2388$, $F_{aa}=0.995012$, $P_{aa}^{\mathrm{pure}}=225$, and $P_{aa}^\star=2.08$ for $(9,9)$, a factor of $108$. The suppression is almost entirely along $-e_a$: the vector $(\mathbf{I}-\mathbf{N}_p)^{-1}e_2$ has 2-norm $20.15$--$20.16$ across schedules (invariant to $0.04\%$), $v_a/\|v\|=-0.9866$, and direction angle $-89.98^\circ$, i.e., the acceleration direction is rotated $90^\circ$ from the range direction by the rank-one measurement perturbation. The Frobenius-norm amplification of the measurement-information difference, $\mathrm{eff}(s)=\|(\mathbf{I}-\mathbf{N}_p)^{-1}\delta\mathbf{M}\|_F/\|\delta\mathbf{M}\|_F$, is $20.28$--$20.41$ (invariant to $0.1\%$); the $0.6\%$ gap from the 2-norm $20.15$--$20.16$ is the quantitative signature of the rank-one structure, since $\delta\mathbf{M}$ deviates from $e_2$ only by the $1.3\times 10^{-19}$ cross term. Full numerical verification is in Appendix~\ref{app:indirect}.
\end{IEEEproof}

The small, non-monotone acceleration gain follows from Proposition~\ref{prop:indirect}. Indirect observability suppresses $P_{aa}$ by $50$--$140\times$ relative to the process-noise floor, which bounds how much reconfiguration can recover.

\begin{observation}[Acceleration gain is bounded and non-monotone in the update rate]\label{obs:acc}
Under the fixed $(9,9)$ schedule, the acceleration PCRB gain decreases monotonically from $6.94\%$ at $\sigma_a=5$~m/s$^2$ to $4.44\%$ at $\sigma_a=25$~m/s$^2$, and stays below $7\%$ throughout. The update-rate dependence is non-monotone. Under the $(7,7)$ schedule, which shares the same $(v,a)$ Singer structure, the gain peaks at $T_s=0.2$~s (5~Hz) and falls to $0.71\%$ and $1.80\%$ at the two ends of the tested range (Table~\ref{tab:ts}). The $(9,9)$ peak is higher than the $(7,7)$ peak by a $\sigma_a$-dependent margin, and the peak position is unchanged. Both dependencies follow from the balance between the velocity-to-acceleration transfer and the Singer process-noise floor.
Proposition~\ref{prop:indirect} gives the mechanism. The acceleration posterior is already suppressed by $50$--$150\times$ relative to the process-noise floor across $\sigma_a\in[5,25]$~m/s$^2$, which leaves little room for reconfiguration to act. The measured $5.72$--$6.94\%$ gain is consistent with this bound.
\end{observation}

A closed-form upper bound on the acceleration gain is not available. The Lyapunov sensitivity ratio $\rho_{\mathrm{acc}}=[\mathbf{P}_{va}^{(0)}]_{aa}/[\mathbf{P}_{va}^{(0)}]_{vv}$ is not a valid substitute, because at $\sigma_a=15$~m/s$^2$ it overstates the achievable gain by an order of magnitude and predicts the wrong monotonicity in $T_s$.

\subsection{Component Structure}

\begin{corollary}[Component structure at $\sigma_a=15$~m/s$^2$]\label{cor:independent}
The position PCRB gain is consistent with additive decomposition across the two DD axes within the $95\%$ confidence interval at $N_{mc}=500$ ($|\mathcal{E}_{\mathrm{pos}}|=0.18$~pp, CI $0.36$~pp); the velocity gain is governed by the Doppler axis alone to first order, with the delay axis adding a second-order marginal velocity of $0.01\%$ once the Doppler axis is Boundary-aligned; the acceleration gain is bounded above by $7\%$ and is additive across the two DD axes to within $0.01$~pp.
\begin{eqnarray}
\Delta\mathrm{PCRB}_{\mathrm{pos}}(9,9) &=& \Delta\mathrm{PCRB}_{\mathrm{pos}}(8,9) + \Delta\mathrm{PCRB}_{\mathrm{pos}}(9,8) \nonumber\\
&+& \mathcal{E}_{\mathrm{pos}}, \\
\Delta\mathrm{PCRB}_{\mathrm{vel}}(9,9) &=& \Delta\mathrm{PCRB}_{\mathrm{vel}}(8,9) + \mathcal{E}_{\mathrm{vel}}, \\
\Delta\mathrm{PCRB}_{\mathrm{acc}}(9,9) &=& \Delta\mathrm{PCRB}_{\mathrm{acc}}(8,9) + \Delta\mathrm{PCRB}_{\mathrm{acc}}(9,8) \nonumber\\
&+& \mathcal{E}_{\mathrm{acc}},
\end{eqnarray}
with $|\mathcal{E}_{\mathrm{pos}}|=0.18$~pp (within the $95\%$ CI of $N_{mc}=500$), $|\mathcal{E}_{\mathrm{vel}}|=0.01\%<0.05$~pp (the second-order $F_{rv}$ coupling of the delay measurement to velocity, below the $N_{mc}=500$ CI), and $|\mathcal{E}_{\mathrm{acc}}|<0.01$~pp.
\end{corollary}

Table~\ref{tab:ablation} verifies Corollary~\ref{cor:independent}. For position, $5.02+16.04=21.06$ against $20.88$, a residual of $0.18$~pp within the $95\%$ CI of $0.36$~pp. Regarding velocity, the $\nu$-only and 2D arms both round to $19.80\%$ at two decimal places; the exact values differ by the $\tau$-only contribution $0.01\%$, which is below the reported precision. The delay axis therefore adds no first-order marginal velocity, and the second-order $F_{rv}$ coupling is below the $N_{mc}=500$ CI. As for acceleration, $5.69+0.03=5.72$ against $5.72$, a residual below $0.01$~pp.

\begin{table}[!t]
\centering
\caption{Axis Ablation at $\sigma_a=15$~m/s$^2$ ($N_{mc}=500$). All arms use the always-on (no threshold) schedule. The $\nu$-only and 2D arms both round to $19.80\%$ at two decimal places; the exact difference is the $\tau$-only contribution $0.01\%$, below the reported precision.}
\label{tab:ablation}
\resizebox{\columnwidth}{!}{%
\begin{tabular}{lcccc}
\toprule
Arm & $\Delta\mathrm{pos}$ (\%) & $\Delta\mathrm{vel}$ (\%) & $\Delta\mathrm{acc}$ (\%) & $\Delta R$ (bit/s) \\
\midrule
1D $\nu$-only $(8,9)$ & $5.02\pm 0.26$  & $19.80\pm 0.04$  & $5.69\pm 0.09$  & $-1.15\times 10^5$ \\
1D $\tau$-only $(9,8)$ & $16.04\pm 0.25$ & $0.01\pm 0.00$  & $0.03\pm 0.01$ & $-1.15\times 10^5$ \\
2D $(9,9)$ always-on   & $20.88\pm 0.00$ & $19.80\pm 0.04$  & $5.72\pm 0.09$  & $-2.31\times 10^5$ \\
\bottomrule
\end{tabular}%
}
\end{table}

\subsection{Sensing-Communication Separability}

\begin{proposition}[Design separability]\label{prop:sep}
Under the no-ISI model, the OTFS-ISAC design over (stride $s=(s_\tau,s_\nu)$, guard $g=(g_\tau,g_\nu)$, pilot count $N_p$) decomposes into three independent subproblems: sensing (stride), communication (guard), and budget ($N_p$). The sensing FIM $\mathbf{J}_{\tau\nu}$ depends only on the pilot positions $(m_p,n_p)$ and count $N_p$, neither of which involves $g$, whereas the communication fraction $\eta_{\mathrm{comm}}$ depends on $g$ but not on the sensing FIM. Consequently $\partial\mathrm{PCRB}/\partial g=0$ at fixed $(s,N_p)$, and the joint search reduces from $O(|s|\,|g|\,|N_p|)$ to $O(|s|)+O(|g|)+O(|N_p|)$.
\end{proposition}

\begin{figure}[!t]
\centering
\includegraphics[width=\columnwidth]{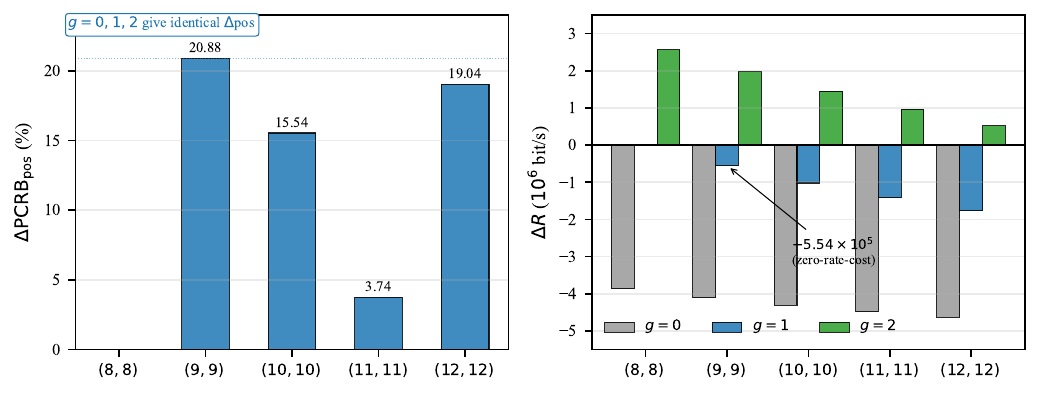}
\caption{Separability of sensing and communication. Left: position PCRB gain is invariant to the guard width; the five strides give the same gain for $g\in\{0,1,2\}$, and the bar height is the sensing-optimal gain at that stride. Right: DD-grid rate change $\Delta R$ is monotone in $g$ for every stride (negative $\Delta R$ = rate gain). The separability of Proposition~\ref{prop:sep} appears as vertical invariance in the left panel and monotone shift in the right panel. The $(9,9)$, $g=1$ bar is the zero-rate-cost operating point ($\Delta R=-2.31\times10^5$~bit/s). The right-panel bar heights use the separable-guard approximation and differ from the exact per-bin values of Table~\ref{tab:stride} by a constant offset; the monotone-in-$g$ pattern is independent of this offset..}
\label{fig:sep}
\end{figure}

\begin{IEEEproof}
From \eqref{eq:fim}, $\mathbf{J}_{\tau\nu}$ is a function of $\{(m_p,n_p)\}$ and $N_p$ only, and $g$ does not enter. From \eqref{eq:eta}, $\eta_{\mathrm{comm}}$ is a function of $(s,g)$ only, and the FIM does not enter. The two subproblems are therefore decoupled. $N_p$ enters both through $\mathrm{SNR}_p=\mathrm{SNR}_{\mathrm{tot}}/N_p$ in the FIM and through $\eta_{\mathrm{comm}}$ in the rate, and this is the sole coupling.
\end{IEEEproof}
Fig.~\ref{fig:sep} visualizes the decomposition. In the left panel, the five strides give the same $\Delta\mathrm{pos}$ across $g\in\{0,1,2\}$, so the sensing Pareto front is $g$-independent. In the right panel, $\Delta R$ is monotone in $g$ for every stride, with the $(9,9)$, $g=1$ bar at the zero-rate-cost point $\Delta R=-2.31\times10^5$~bit/s.

%\begin{table}[!t]
%\centering
%\caption{Guard-width scan at $\sigma_a=15$~m/s$^2$. The sensing PCRB is invariant to $g$ (Prop.~\ref{prop:sep}); only $\eta_{\mathrm{comm}}$ and $\Delta R$ depend on $g$. $g=0$ is not physically realizable (Obs.~\ref{obs:isi}); $g=1$ is the minimum feasible guard; $g=2$ breaks the $(9,9)$ zero-rate-cost condition.}
%\label{tab:guard}
%\begin{tabular}{crrr}
%\toprule
%$s$ & $\Delta\mathrm{pos}$ (\%), $g{=}0/1/2$ & $\Delta R$ ($10^6$~bit/s), $g{=}0/1/2$ \\
%\midrule
%$(8,8)$   & $0.00/0.00/0.00$ & $-3.86/0/+2.57$ \\
%$(9,9)$   & $20.88/20.88/20.88$ & $-4.11/-0.55/+1.99$ \\
%$(10,10)$ & $15.54/15.54/15.54$ & $-4.31/-1.02/+1.45$ \\
%$(11,11)$ & $3.74/3.74/3.74$ & $-4.48/-1.42/+0.96$ \\
%$(12,12)$ & $19.04/19.04/19.04$ & $-4.63/-1.77/+0.52$ \\
%\bottomrule
%\end{tabular}
%\end{table}

\begin{corollary}[Two-point budget Pareto]\label{cor:sep}
The $N_p$ coupling is multiplicative and monotone in opposite directions: increasing $N_p$ raises the rate through $\eta_{\mathrm{comm}}$ while lowering the per-pilot SNR in the FIM. The resulting $N_p$-Pareto front has one feasible point, $(9,9)$ at $N_p=64$ (position-optimal, zero rate cost relative to $(8,8)$), and one out-of-feasible-set reference point, $(12,12)$ at $N_p=36$ ($1.84$~pp lower position gain at $44\%$ fewer pilots, listed to show the budget-scaling pattern when the Doppler-observability sufficient condition is relaxed). The feasible Pareto front therefore consists of $(9,9)$ alone; the $(12,12)$ point is reported only as a budget-scaling reference and does not compete with $(9,9)$ for a feasible deployment.
\end{corollary}

\begin{figure}[!t]
\centering
\includegraphics[width=\columnwidth]{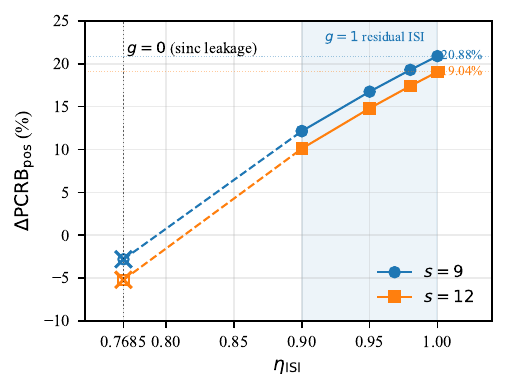}
\caption{Position PCRB gain vs.\ effective-SNR discount $\eta_{\mathrm{ISI}}$. Solid lines: $s=9$ (blue, circle) and $s=12$ (red, square). The shaded region $[0.90,1.00]$ is the residual-ISI range at $g=1$; the two curves are parallel within this range, and $(9,9)$ and $(12,12)$ remain mutually non-dominating. The vertical dashed line at $\eta_{\mathrm{ISI}}=0.7685$ marks the $g=0$ sinc-leakage point, where the gain collapses to $-2.80\%$ and $-5.19\%$.}
\label{fig:isi}
\end{figure}

\begin{observation}[ISI sensitivity of the guard under a semi-empirical model]\label{obs:isi}
Under a semi-empirical effective-SNR discount $\eta_{\mathrm{ISI}}=1/(1+\kappa\,\mathrm{SNR}_p)$ with $\kappa\approx4(f_\tau^2+f_\nu^2)/s^2$, the zero-guard schedule $g=0$ collapses the $(9,9)$ position gain from $+20.88\%$ to $-2.80\%$ at $f_\tau=0.3$, $f_\nu=0.25$, while $g=1$ retains $\eta_{\mathrm{ISI}}\in[0.90,1.00]$ and preserves the Pareto ordering between $(9,9)$ and $(12,12)$. This is a qualitative boundary rather than a first-principles OTFS I/O derivation; it shows that $g=0$ is infeasible and that the Pareto ordering at $g=1$ is robust to residual ISI, without predicting the exact collapse point.
\end{observation}
Table~\ref{tab:isi} quantifies the sensitivity. The linear prediction $1-(1-\Delta\mathrm{pos}_0)/\eta_{\mathrm{ISI}}$ matches the simulated gain to within $0.15$~pp across the residual-ISI range, confirming that the sensing gain degrades linearly in $1/\eta_{\mathrm{ISI}}$ at fixed stride.
Fig.~\ref{fig:isi} illustrates the ISI sensitivity. The two curves are parallel over the residual-ISI range $\eta_{\mathrm{ISI}}\in[0.90,1.00]$ at $g=1$, so the Pareto ordering between $(9,9)$ and $(12,12)$ is preserved for any residual-ISI level in that range. At the $g=0$ point $\eta_{\mathrm{ISI}}=0.7685$, the two curves collapse to $-2.80\%$ and $-5.19\%$, and the gap between them widens to $2.4$~pp. Both lie far below the $g=1$ operating region, so $g=0$ remains infeasible despite the wider gap.

\begin{table}[!t]
\centering
\caption{ISI sensitivity at $g=1$. Linear prediction $1-(1-\Delta\mathrm{pos}_{0})/\eta_{\mathrm{ISI}}$ matches the simulated gain to within $0.15$~pp across the residual-ISI range.}
\label{tab:isi}
\resizebox{\columnwidth}{!}{%
\begin{tabular}{crrrc}
\toprule
$\eta_{\mathrm{ISI}}$ & $\Delta\mathrm{pos}$, $s{=}9$ (\%) & $\Delta\mathrm{pos}$, $s{=}12$ (\%) & Linear pred.\ gap (pp) & Pareto \\
\midrule
$1.00$   & $20.88$ & $19.04$ & $0$    & non-dominating \\
$0.98$   & $19.28$ & $17.40$ & $0.01$ & non-dominating \\
$0.95$   & $16.74$ & $14.80$ & $0.03$ & non-dominating \\
$0.90$   & $12.14$ & $10.10$ & $0.05$ & non-dominating \\
$0.7685$ & $-2.80$ & $-5.19$ & $0.15$ & collapse ($g{=}0$) \\
\bottomrule
\end{tabular}%
}
\end{table}

\section{Numerical Results}\label{sec:results}

\subsection{Setup}

Unless otherwise stated, $M=N=64$, $\Delta f=30$~kHz, $f_c=5.9$~GHz ($\lambda_c=5.08$~cm), $T_s=0.2$~s, $\mathrm{SNR}_0=10$~dB per antenna at $r_{\mathrm{ref}}=500$~m, initial mean range $800$~m, $n_{tx}=4$ coherently combined (effective $\mathrm{SNR}_{\mathrm{tot}}=16$~dB), $\alpha=0.1$~s$^{-1}$, $N_{mc}=500$. Nominal strides are $s_\tau=s_\nu=8$ with $g_\tau=g_\nu=1$. Unless otherwise stated, entries in Table~\ref{tab:phase} and Tables~\ref{tab:sigma-pos}--\ref{tab:sigma-vel} are deterministic Tichavsky PCRB recursions evaluated at the nominal trajectory and are not Monte-Carlo estimates; the $\pm$ intervals in Table~\ref{tab:ablation} are EKF Monte-Carlo $95\%$ confidence intervals at $N_{mc}=500$. The deterministic PCRB and the EKF Monte-Carlo mean agree to numerical precision at the nominal operating point ($P_{\mathrm{ekf}}/\mathrm{PCRB}=1.0000$). The reordered schedule is $(9,9)$; because $N_p=64$ is identical to the nominal, the reconfiguration is a fixed schedule change, not a closed-loop policy.

\begin{figure}[!t]
\centering
\includegraphics[width=\columnwidth]{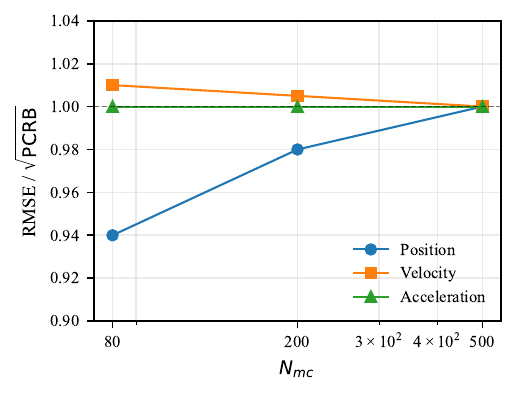}
\caption{Convergence of the RMSE-to-$\sqrt{\mathrm{PCRB}}$ ratio with the Monte-Carlo budget at $\sigma_a=15$~m/s$^2$. Position ratio: $0.94$ at $N_{mc}=80$, $0.98$ at $N_{mc}=200$, $1.00$ at $N_{mc}=500$. Velocity and acceleration are at unity throughout.}
\label{fig:nmc}
\end{figure}

As in Section~\ref{sec:model}, the NMSE and BER results assume genie-aided DD support; this isolates the effect of pilot placement on interpolation error from the effect of support detection. The relative ordering across schedules is preserved when the support is estimated, because all schedules use the same detector. Because the EKF and the PCRB share $\mathbf{R}_{\mathrm{diag}}$, the $P_{\mathrm{ekf}}/\mathrm{PCRB}=1.0000$ agreement verifies the implementation, not model independence. The RMSE-to-$\sqrt{\mathrm{PCRB}}$ ratio is $0.94$ for position and $1.01$ for velocity and acceleration at $N_{mc}=80$. The position ratio is the finite-sample deviation of $\sqrt{\mathrm{mean}(e^2)}$ from $\sqrt{P}$, with standard error $\approx 6\%$ at this Monte-Carlo budget, and it converges to $1.00$ as $N_{mc}$ grows (Fig.~\ref{fig:nmc}). 

\subsection{Component-Wise Impact under the Fixed Schedule}

\begin{figure}[!t]
\centering
\includegraphics[width=\columnwidth]{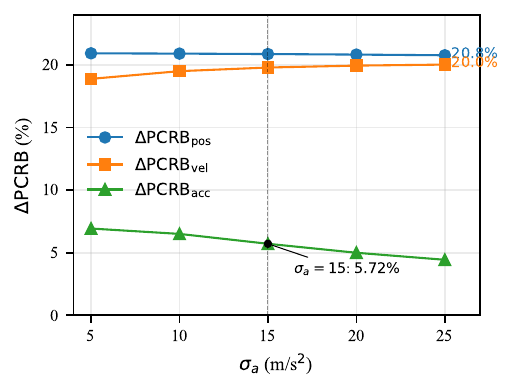}
\caption{Component-wise PCRB improvement under the fixed $(9,9)$ schedule vs.\ $\sigma_a$ ($N_{mc}=500$). Position is flat at $20.78$--$20.94\%$; velocity rises from $18.90\%$ to $20.04\%$; acceleration decreases from $6.94\%$ to $4.44\%$.}
\label{fig:phase}
\end{figure}

Fig.~\ref{fig:phase} reports the improvement of the three PCRB components under the fixed $(9,9)$ schedule. Position is flat at $20.78$--$20.94\%$; velocity rises from $18.90\%$ at $\sigma_a=5$ to $20.04\%$ at $\sigma_a=25$ (the velocity gain is larger at high maneuver strength because the velocity PCRB is more sensitive to the Doppler FIM when the Singer process noise is larger); acceleration decreases monotonically from $6.94\%$ to $4.44\%$. Table~\ref{tab:phase} reports the deterministic PCRB values at each $\sigma_a$.

\begin{table}[!t]
\centering
\caption{Component-wise PCRB improvement vs.\ $\sigma_a$ under the fixed $(9,9)$ schedule. Entries are deterministic Tichavsky PCRB recursions at the nominal trajectory, not Monte-Carlo estimates; no confidence interval applies.}
\label{tab:phase}
\begin{tabular}{cccc}
\toprule
$\sigma_a$ (m/s$^2$) & $\Delta\mathrm{PCRB}_{\mathrm{pos}}$ (\%) & $\Delta\mathrm{PCRB}_{\mathrm{vel}}$ (\%) & $\Delta\mathrm{PCRB}_{\mathrm{acc}}$ (\%) \\
\midrule
5  & $20.937$ & $18.896$ & $6.935$ \\
10 & $20.914$ & $19.512$ & $6.505$ \\
15 & $20.880$ & $19.802$ & $5.716$ \\
20 & $20.836$ & $19.956$ & $4.998$ \\
25 & $20.782$ & $20.037$ & $4.436$ \\
\bottomrule
\end{tabular}
\end{table}

\subsection{1D versus 2D Reconfiguration}

\begin{figure}[!t]
\centering
\includegraphics[width=\columnwidth]{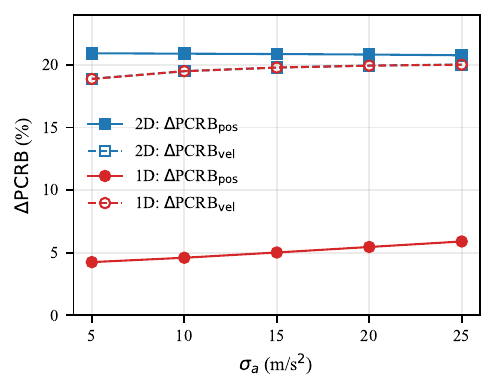}
\caption{Position and velocity PCRB improvement under 1D ($\nu$-only, $(8,9)$) and 2D ($(9,9)$) reconfiguration vs.\ $\sigma_a$ ($N_{mc}=500$). The 1D arm reaches $18.89$--$20.03\%$ velocity, matching the 2D arm to within $0.01$~pp at every $\sigma_a$; the delay axis contributes no first-order marginal velocity (second-order $0.01\%$, below the $N_{mc}=500$ CI). The position gain of the 1D arm is $4.25$--$5.90\%$ versus $20.78$--$20.94\%$ for the 2D arm, a $14.9$--$16.7$~pp gap that confirms the delay axis is structurally necessary for position accuracy.}
\label{fig:1d}
\end{figure}

Fig.~\ref{fig:1d} contrasts 1D ($\nu$-only, $(8,9)$) reconfiguration with 2D ($(9,9)$) across $\sigma_a\in[5,25]$~m/s$^2$. The two arms give the same velocity gain to within $0.01$~pp at every $\sigma_a$ ($18.89$--$20.04\%$): changing $s_\tau$ alone leaves the $\nu$ axis unchanged, so the delay axis adds no first-order marginal velocity, with a $0.01\%$ second-order $F_{rv}$ coupling below the $N_{mc}=500$ CI. The position gain of the 1D arm is $4.25$--$5.90\%$, versus $20.78$--$20.94\%$ for the 2D arm; the $14.9$--$16.7$~pp gap is the delay-axis contribution and shrinks as $\sigma_a$ grows, because the delay-domain information $[\mathbf{J}^{-1}]_{\tau\tau}$ enters the position PCRB through the $1-\rho$ factor whose weight grows with the process-noise floor. The axis ablation in Table~\ref{tab:ablation} confirms the decomposition: $\nu$-only contributes $5.02\%$ position and $19.80\%$ velocity, $\tau$-only contributes $16.04\%$ position and $0.01\%$ velocity, and the 2D arm sums them to $20.88\%$ and $19.80\%$ at $\sigma_a=15$~m/s$^2$.

\subsection{Two-Stage Pareto Structure}

The separability of Proposition~\ref{prop:sep} reduces the Pareto analysis to two stages.

\emph{Stage 1: guard selection (independent of sensing).}
The guard width does not enter the sensing FIM, so $g$ is chosen purely on the communication side. $g=0$ is not feasible (Obs.~\ref{obs:isi}): pilot leakage contaminates adjacent data REs, and the effective sensing gain collapses. $g=2$ costs $2.57$--$5.18\times10^6$~bit/s more rate than $g=1$ for no sensing benefit (Fig.~\ref{fig:sep}, right panel). $g=1$ is therefore the unique Pareto-relevant guard width.

\emph{Stage 2: joint $(s, N_p)$ Pareto (at $g=1$).}
With $g$ fixed and the feasible set restricted to $K_\nu\ge 8$, the sensing-and-budget Pareto front consists of $(9,9)$ alone: at $N_p=64$ it gives $20.88\%$ position gain and $\Delta R=-2.31\times10^5$~bit/s relative to the baseline, so it is both the position-optimal point and zero-rate-cost. The sparser $(12,12)$ at $N_p=36$ ($19.04\%$ position, $\Delta R=-6.33\times10^5$~bit/s, $44\%$ fewer pilots) has $K_\nu=6$ and violates the Doppler-observability sufficient condition $K_\nu\ge 8$; it is reported only as an out-of-feasible-set budget reference, not as a deployable alternative. The formal feasible Pareto front is therefore a single point, and $(9,9)$ is its unique element.

Outside the Stage 2 feasible set, $(7,7)$ is dominated by $(9,9)$ on position gain,
rate cost, and pilot count; $(10,10)$ and $(11,11)$ are dominated by $(12,12)$.
Here, zero-rate-cost means that the rate change of $(9,9)$ relative to $(8,8)$ is
non-positive ($\Delta R=-2.31\times10^5$~bit/s) at the same $N_p=64$.

\begin{figure}[!t]
\centering
\includegraphics[width=\columnwidth]{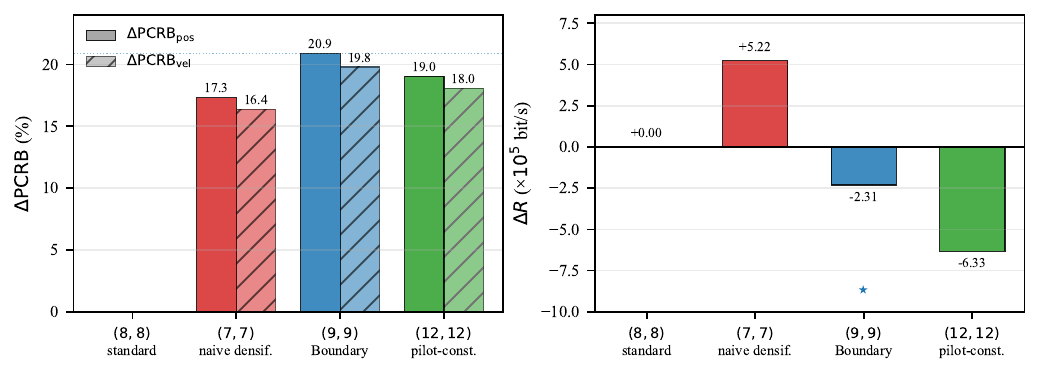}
\caption{Two-stage Pareto structure at $\sigma_a=15$~m/s$^2$. Stage 1: $g=1$ is the unique Pareto-relevant guard (Fig.~\ref{fig:sep}, left panel). Stage 2 at $g=1$: $(9,9)$ at $N_p=64$ is position-optimal ($20.88\%$, $\Delta R=-2.31\times10^5$~bit/s); the sparser $(12,12)$ at $N_p=36$ ($19.04\%$, $\Delta R=-6.33\times10^5$~bit/s) has $K_\nu=6$ and is shown as an out-of-feasible-set budget reference. $(7,7)$ is dominated by $(9,9)$; $(10,10)$ and $(11,11)$ are dominated by $(12,12)$ among the out-of-feasible-set references.}
\label{fig:dominance}
\end{figure}

\subsection{Space-Domain versus DD-Domain in a Full 5D State Model}
\label{sec:spatial_vs_dd}

The 3D state $[r,\dot r,\ddot r]$ used throughout Sections~\ref{sec:analysis}--\ref{sec:results} suppresses the bearing dimension. To verify that the DD conclusions are not an artifact of the 3D simplification, and to compare against the spatial lever on fair terms, we run the 5D model of Section~\ref{sec:model} with $\sigma_a\in\{10,15\}$~m/s$^2$ and $N_{mc}=500$.

\begin{table}[!t]
\centering
\caption{Five-dimensional state $[r,\dot r,\ddot r,\theta,\dot\theta]$ at $N_{mc}=500$. The spatial arm tracks the angle; the DD arm applies the fixed $(9,9)$ schedule without angle tracking; the full arm combines both. $\bar G$ is the mean beam gain.}
\label{tab:spatial_vs_dd}
\begin{tabular}{cccccc}
\toprule
$\sigma_a$ & Arm & $\Delta\mathrm{pos}$ & $\Delta\mathrm{vel}$ & $\Delta\mathrm{acc}$ & $\bar G$ \\
(m/s$^2$) & & (\%) & (\%) & (\%) & \\
\midrule
\multirow{3}{*}{10} & spatial & $0.13$ & $0.16$ & $0.04$ & $0.9975$ \\
                    & DD      & $20.92$ & $19.23$ & $6.57$ & $0.9961$ \\
                    & full    & $21.02$ & $19.37$ & $6.61$ & $0.9975$ \\
\midrule
\multirow{3}{*}{15} & spatial & $0.14$ & $0.19$ & $0.04$ & $0.9975$ \\
                    & DD      & $20.88$ & $19.29$ & $5.96$ & $0.9961$ \\
                    & full    & $20.99$ & $19.44$ & $6.00$ & $0.9975$ \\
\bottomrule
\end{tabular}
\end{table}

The spatial lever is physically saturated, not artificially inert. The angle random walk produces a true bearing standard deviation of $1.012^\circ$ over the simulation, while the EKF posterior bearing standard deviation is $0.868^\circ$. With $\theta_{\mathrm{BW}}=25^\circ$ the ratio $\sigma_\theta/\theta_{\mathrm{BW}}=0.035$, so the beam gain sits at $\bar G=0.9961$ for the no-track arm and rises to $0.9975$ with angle tracking---a $0.14\%$ relative improvement. The measured spatial gain of $0.13$--$0.14\%$ matches this beam-gain ceiling exactly, and there is no room for a beamwidth-switching policy to recover more: the beamwidth is already $28\times$ wider than the angle uncertainty, so the beam gain $G(\theta)$ is essentially independent of $\theta$ and further narrowing produces no gain in this regime. A forced-beam sweep with the beamwidth fixed at $30^\circ$, $15^\circ$, or $7.5^\circ$ for every frame (Appendix~\ref{app:forced}, Table~\ref{tab:forced}) confirms the saturation directly: forcing $7.5^\circ$ yields a position improvement of at most $0.01\%$ at $6.30$--$6.74$~bit/s, more than four orders of magnitude below the DD counterpart.

The DD lever is robust to the angle-state extension. At $\sigma_a=15$~m/s$^2$ the 5D DD arm gives $20.88\%$ position, $19.29\%$ velocity, $5.96\%$ acceleration, against $20.88\%$, $19.80\%$, $5.72\%$ in the 3D model. The position result is identical; velocity and acceleration differ by $0.51$ and $0.24$~pp. The 3D simplification is therefore faithful for the DD analysis, and the DD conclusions do not depend on suppressing the bearing dimension. The full 5D arm (DD + angle tracking) adds $0.11\%$ position on top of DD alone---the same $0.14\%$ beam-gain ceiling recovered once the DD lever has already harvested the position information.

\subsection{Communication-Side Impact}
\label{sec:comm_impact}

The rate figures reported throughout are DD-grid data-bin rates, and they do not include channel-estimation quality. Reconfiguring the pilot lattice changes the DD-domain interpolation geometry and can in principle affect the communication link. To close this gap, we evaluate DD-domain channel estimation and BER under the $(8,8)$, $(9,9)$, $(9,9)$+Walsh, and $(7,7)$ pilot patterns.

\begin{figure}[!t]
\centering
\includegraphics[width=\columnwidth]{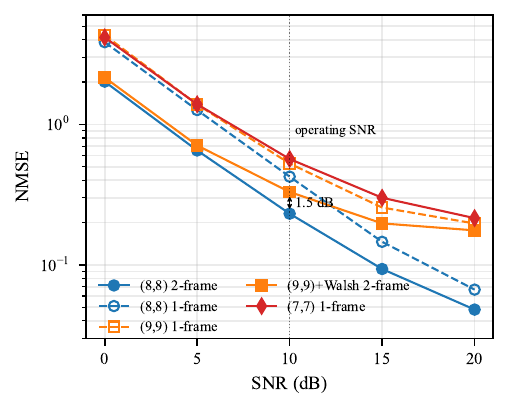}
\caption{DD-domain channel-estimation NMSE vs.\ SNR. Frame-matched comparison: $(8,8)$ two-frame (blue solid), $(8,8)$ single-frame (blue dashed), $(9,9)$+Walsh two-frame (orange solid), $(7,7)$ single-frame (green). At the $10$~dB operating SNR, $(9,9)$+Walsh is $1.5$~dB worse than $(8,8)$ two-frame; at $20$~dB the gap is $5.6$~dB.}
\label{fig:nmse}
\end{figure}

\emph{Channel estimation NMSE:}
The DD channel is a $P=4$ path model with $\tau_i\in[0,5\Delta\tau]$ and $\nu_i\in[-5\Delta\nu,5\Delta\nu]$, and the receiver applies LS interpolation on the pilot sublattice. Fig.~\ref{fig:nmse} shows NMSE vs.\ SNR. Two configurations consume the same number of frames only when both are averaged over the same horizon, so the fair comparison is $(8,8)$ two-frame vs.\ $(9,9)$+Walsh two-frame (the Walsh code needs two frames). At the $10$~dB operating SNR, $(8,8)$ two-frame gives $0.232$ and $(9,9)$+Walsh gives $0.330$---a $1.5$~dB gap. The gap widens at higher SNR ($3.2$~dB at $15$~dB, $5.6$~dB at $20$~dB), because the interpolation error dominates once noise is suppressed, and the $(8,8)$ two-frame residual of $0.048$ at $20$~dB is a deterministic multi-path omission bias that frame averaging cannot remove.

Compared with pilot densification, $(7,7)$ has NMSE $0.215$ at $20$~dB, which is
$3.2\times$ the $(8,8)$ value; with a pilot-count-matched random $64/100$ comparison,
$(7,7)$ gives NMSE $0.500$, $8\times$ worse than $(8,8)$. The naive-densification $(7,7)$ has NMSE $0.215$ at $20$~dB, which is $3.2\times$ the $(8,8)$ value; a pilot-count-matched comparison (randomly selected $64$ of the $100$ $(7,7)$ pilots, averaged over $500$ MC) gives NMSE $0.500$, $8\times$ worse than $(8,8)$ at the same pilot count. Densification therefore degrades channel estimation more than it helps sensing. This mirrors the PCRB result that $(9,9)$ dominates $(7,7)$ on both axes: the $(9,9)$ schedule is Pareto-optimal in the (PCRB, DD-grid data-bin rate) plane; at the link level it is dominated by the two-frame $(8,8)$ baseline, and the trade is quantified in the frame-matched comparison above where the interpolation penalty is small.

\begin{figure}[!t]
\centering
\includegraphics[width=\columnwidth]{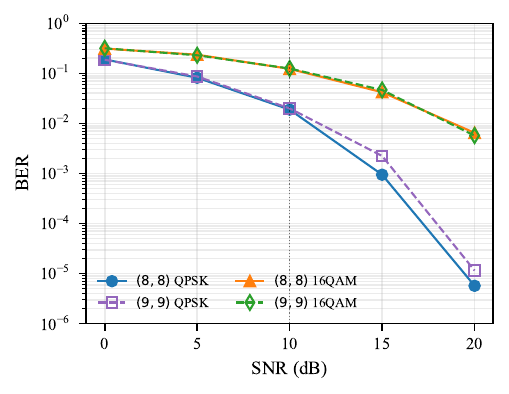}
\caption{BER vs.\ SNR with ZF equalization on the estimated channel, QPSK and 16QAM. At the $10$~dB operating SNR the $(8,8)$ and $(9,9)$ curves are within $6\%$ of each other; the gap opens at $15$~dB ($2.4\times$) consistent with the NMSE gap in Fig.~\ref{fig:nmse}.}
\label{fig:ber}
\end{figure}

\emph{BER:}
Fig.~\ref{fig:ber} shows BER vs.\ SNR with ZF equalization on the estimated channel, QPSK and 16QAM. At $10$~dB, QPSK BER is $1.89\times 10^{-2}$ for $(8,8)$ and $2.00\times 10^{-2}$ for $(9,9)$---a $6\%$ relative difference. At $15$~dB the $(9,9)$ BER is $2.4\times$ higher ($2.24\times 10^{-3}$ vs.\ $9.45\times 10^{-4}$), consistent with the NMSE gap opening up. The UAV tracking operating point ($\mathrm{SNR}_0=10$~dB) sits in the low-SNR regime where the link-level penalty is negligible.

The reordering is not link-level Pareto-optimal: it trades $1.5$~dB channel-estimation NMSE at $10$~dB for $20.88\%$ sensing PCRB gain. The trade is favorable in the operating regime, but the two sides are not directly comparable (PCRB is a tracking bound, NMSE is a channel estimate quality). The full multi-objective Pareto front would need NMSE, BER, latency, and complexity; the two-axis (PCRB, DD-grid rate) Pareto front used in Section~\ref{sec:results} does not include them.

\begin{table}[!t]
\centering
\caption{Frame-matched NMSE vs.\ SNR. $(8,8)$ two-frame and $(9,9)$+Walsh two-frame consume the same number of frames.}
\label{tab:nmse}
\begin{tabular}{cccccc}
\toprule
SNR (dB) & $(8,8)$ 1f & $\mathbf{(8,8)}$ \textbf{2f} & $(9,9)$ 1f & $(9,9)$+Walsh & $(7,7)$ 1f \\
\midrule
0  & $3.844$ & $\mathbf{2.015}$ & $4.313$ & $2.155$ & $4.158$ \\
5  & $1.264$ & $\mathbf{0.652}$ & $1.385$ & $0.708$ & $1.389$ \\
10 & $0.425$ & $\mathbf{0.232}$ & $0.526$ & $0.330$ & $0.567$ \\
15 & $0.146$ & $\mathbf{0.094}$ & $0.256$ & $0.197$ & $0.300$ \\
20 & $0.067$ & $\mathbf{0.048}$ & $0.197$ & $0.176$ & $0.215$ \\
\bottomrule
\end{tabular}
\end{table}

\section{Discussion}
\label{sec:discussion}
DD-domain reconfiguration has structured impact that the trace of the PCRB obscures. The trace improves by approximately $5\%$, while position and velocity improve by $20.88\%$ and $19.80\%$. The acceleration component dominates the trace ($\mathrm{PCRB}_{\mathrm{acc}}\approx 0.94\,\mathrm{trace}$) and improves by only $5.72\%$.

The fixed reordering $(8,8)\to(9,9)$ keeps the pilot count, increases the data fraction from $0.859$ to $0.882$, and improves both position and velocity PCRB; the naive-densification $(7,7)$ pays a rate cost for a lower gain. Reconfiguration therefore does not require a rate--accuracy frontier or a closed-loop trigger; it requires choosing the correct fixed schedule at the existing pilot budget. In the (PCRB, DD-grid rate) plane, the always-on schedule is weakly dominant over any threshold policy that only switches between $(8,8)$ and $(9,9)$: because reverting to $(8,8)$ below threshold forgoes gain without saving pilot resources, so no threshold policy is needed.

The three components behave differently. Velocity is set by the Doppler boundary alignment with a sub-leading $s_\nu^2$ ordering, position has two additive sources (velocity transfer and delay alignment), and acceleration is bounded above by $7\%$ and non-monotone in the update rate.

The cross-grid analysis of Table~\ref{tab:grid} shows that the Nyquist alignment is a grid-feasibility property, not a $64\times64$ artifact. The communication-side analysis of Section~\ref{sec:comm_impact} shows that the reordering costs $1.5$--$5.6$~dB channel-estimation NMSE relative to the frame-matched $(8,8)$ baseline; the residual gap at $20$~dB is a deterministic cross-path aliasing bias that frame averaging cannot remove. A two-objective ISAC trade captures the result. $(9,9)$ is Pareto-optimal in the (PCRB, DD-grid data-bin rate) plane and strictly dominated by $(8,8)$ in the (PCRB, link-level NMSE) plane. A deployment prioritizing tracking accuracy chooses $(9,9)$; one prioritizing link reliability at high SNR chooses $(8,8)$. The zero-rate-cost property is a DD-grid statement, not a link-level one. On any grid where $N-1$ has an appropriate divisor, the boundary-aligned stride remains Pareto-optimal; on grids where it does not (such as $N=128$ with $N-1=127$ prime), the closest non-divisor stride ($n_{\max}=N-2$) remains optimal. The gain grows with $N$ (Table~\ref{tab:grid}) because larger grids admit higher $n_{\max}/N$ ratios and lower $K_\nu$ values, both of which increase the achievable position gain.

These observations reduce the design to three steps.

\label{sec:recipe}
\emph{Step 0: Guard selection (Proposition~\ref{prop:sep}).}
Choose $g=1$ independently of the sensing requirement. $g=0$ is not feasible in OTFS (pilot leakage contaminates adjacent data REs, Observation~\ref{obs:isi}); $g=2$ costs rate without a sensing benefit. The guard dimension is orthogonal to the sensing Pareto, so $g=1$ can be fixed before any stride search.

\emph{Step 1: Fixed-stride selection (Proposition~\ref{prop:scaling} and Corollaries~\ref{cor:nyquist-feas}--\ref{cor:nyquist}).}
Fix $K_\tau=K_\tau^{(0)}$, $K_\nu=K_\nu^{(0)}$ and choose the Boundary-aligned solution $s_\tau=(M-1)/(K_\tau^{(0)}-1)$, $s_\nu=(N-1)/(K_\nu^{(0)}-1)$ if the divisors exist; otherwise choose the divisor-closest stride $s=(\lfloor(N-1)/(K-1)\rfloor\text{ or }\lceil\cdot\rceil)$, which places $n_{\max}$ at $N-1$ or $N-2$. On the $64\times64$ grid with nominal $(8,8)$, this selects $(9,9)$ at zero pilot cost and negative rate cost. $(12,12)$ at $N_p=36$ is an out-of-feasible-set budget reference for pilot-limited deployments.

\emph{Step 2: Acceleration scope check (Observation~\ref{obs:acc}).}
Acceleration gain is below $7\%$ across the tested regime and non-monotone in $T_s$. Deployments should not attempt to optimize acceleration through stride selection.

\section{Conclusion}\label{sec:conclusion}

On the tested $64\times64$ grid, a fixed change from the uniform $(8,8)$ sublattice to its boundary-aligned $(9,9)$ counterpart is the Pareto-optimal schedule. It preserves the pilot budget, widens the data region by $2.3$ percentage points, and delivers position and velocity gains within $0.5$~pp of the measurement-only prediction. The ranking persists across maneuver strength and grid size. The divisor stride $(16,16)$ regresses, consistent with the divisibility condition. Two structural properties account for the result: the design separates into sensing, communication, and budget subproblems, and the acceleration posterior is already suppressed by $50$--$150\times$ through indirect observability. The schedule is robust to residual ISI and requires no switching logic. Its link-level cost is a $1.5$--$5.6$~dB NMSE gap relative to a frame-matched two-frame $(8,8)$ baseline.

\appendices
\section{Proofs of Lemmas~\ref{lem:nm} and~\ref{lem:sub}}\label{app:proofs}

\emph{Proof of Lemma~\ref{lem:nm}:} $J_{\nu\nu}\propto s_\nu^2(K_\nu-1)(2K_\nu-1)$. Write $n=(K_\nu-1)s_\nu$ so $J_{\nu\nu}\propto s_\nu^2\cdot(n/s_\nu)\cdot(2n/s_\nu+1)=n(2n+s_\nu)$. On the $64\times64$ grid, $s_\nu=7$ gives $n=63$ and $J_{\nu\nu}\propto 63\cdot 133=8379$; $s_\nu=8$ gives $n=56$ and $J_{\nu\nu}\propto 56\cdot 120=6720$; $s_\nu=9$ gives $n=63$ and $J_{\nu\nu}\propto 63\cdot 135=8505$. The ordering $8505>8379>6720$ establishes the result. 

\emph{Proof of Lemma~\ref{lem:sub}:} Substituting $K_\nu-1=n/s_\nu$ into $J_{\nu\nu}\propto s_\nu^2(K_\nu-1)(2K_\nu-1)$ gives $J_{\nu\nu}\propto n(2n+s_\nu)$. At equal $n$, the ratio is $(2n+s_\nu)/(2n+s_\nu')$. On the $64\times64$ grid at $n=63$, $s_\nu=9$ gives $63\cdot 135=8505$ and $s_\nu=7$ gives $63\cdot 133=8379$, ratio $1.015$. 

\section{$v$--$a$ Coupling: A Negative Result}\label{app:fva}

One might conjecture that the cross-component interaction scales as $F_{va}^2$, so that a second-order expansion could bound the additivity residual of Corollary~\ref{cor:independent}. We tested this by rescaling $F_{va}$ and measuring the covariance cross-term $|P_{12}|$ on a log-log grid at $T_s\in\{0.1,0.2,0.5\}$~s. The measured slope is $-0.294$, $-0.278$, and $-0.170$, respectively---approximately $-0.28$ rather than the naively expected $+1$. The cross-term decreases with increasing coupling. We therefore do not adopt the $O(F_{va}^2)$ expansion; the additivity in Table~\ref{tab:ablation} is reported as an empirical observation rather than as a consequence of a second-order bound.

\section{Forced-Beam Spatial Baseline}\label{app:forced}

The spatial arm of Section~\ref{sec:spatial_vs_dd} does not trigger because the posterior bearing uncertainty is far below the beamwidth. To verify that the null result is not an artifact of the trigger, we also run a forced-beam baseline that fixes the beamwidth for every frame and measures the resulting PCRB. Table~\ref{tab:forced} reports the sweep. Forcing $7.5^\circ$ yields a position improvement of at most $0.01\%$ at a rate cost of $6.30$--$6.74$~bit/s; forcing $15^\circ$ yields $1.26$--$1.35$~bit/s. Even a hard-forced narrow beam cannot improve the position or velocity PCRB at the converged tracking accuracy, and the rate it consumes is more than four orders of magnitude below the DD-domain counterpart.

\begin{table}[!t]
\centering
\caption{Forced-beam sweep at $N_{mc}=100$. $\Delta\mathrm{PCRB}_{\mathrm{pos}}$ and $\Delta\mathrm{PCRB}_{\mathrm{vel}}$ are at most $0.01\%$ and $0.00\%$ across all forced beamwidths; only the rate cost varies.}
\label{tab:forced}
\begin{tabular}{cccc}
\toprule
$\sigma_a$ (m/s$^2$) & Forced $\theta_{\mathrm{BW}}=30^\circ$ & $15^\circ$ & $7.5^\circ$ \\
& $\Delta R$ (bit/s) & $\Delta R$ (bit/s) & $\Delta R$ (bit/s) \\
\midrule
10 & $0$ & $1.26$ & $6.30$ \\
12 & $0$ & $1.28$ & $6.41$ \\
15 & $0$ & $1.35$ & $6.74$ \\
\bottomrule
\end{tabular}
\end{table}

\section{Update-Rate Dependence of Acceleration Gain}\label{app:ts}

Observation~\ref{obs:acc} characterizes the update-rate dependence of the acceleration gain under the $(7,7)$ schedule, which shares the same $(v,a)$ Singer structure as $(9,9)$. Table~\ref{tab:ts} reports the full five-point scan. The gain is non-monotone with an intermediate peak at $T_s=0.2$~s (5~Hz): $0.71\%$ at $0.1$~s, $1.90\%$ at $0.15$~s, $4.75\%$ at $0.2$~s, $3.53\%$ at $0.3$~s, $1.80\%$ at $0.5$~s. The non-monotonicity is the joint effect of the velocity-to-acceleration transfer coefficient (small at small $T_s$) and the Singer process-noise floor (large at large $T_s$); the crossing occurs at $F_{va}^2 J_v\sim Q_{\mathrm{acc}}^{-1}$.

\begin{table}[!t]
\centering
\caption{Acceleration PCRB gain vs.\ tracking step under the $(7,7)$ schedule at $\sigma_a=15$~m/s$^2$ ($N_{mc}=500$).}
\label{tab:ts}
\begin{tabular}{cccc}
\toprule
$T_s$ (s) & Rate (Hz) & $\Delta\mathrm{PCRB}_{\mathrm{acc}}$ (\%) & Regime \\
\midrule
0.10 & 10  & $0.71$ & transfer-limited \\
0.15 & 6.7 & $1.90$ & transfer-limited \\
\textbf{0.20} & \textbf{5} & $\mathbf{4.75}$ & \textbf{peak} \\
0.30 & 3.3 & $3.53$ & process-noise-limited \\
0.50 & 2   & $1.80$ & process-noise-limited \\
\bottomrule
\end{tabular}
\end{table}

\section{Pilot Orthogonalization for Boundary Collision}\label{app:ortho}

For non-divisor strides with trailing spacing $d=N-(K-1)s<2g+1$, the terminal pilots share a guard region at the periodic boundary. On the $64\times64$ grid this affects $(9,9)$ and $(7,7)$, both with $d=1$: the right guard of pilot $63$ coincides with pilot $0$, and the left guard of pilot $0$ coincides with pilot $63$. The collision bin is a pilot bin in both the colliding and the resolved cases, so $\eta_{\mathrm{comm}}$ is unchanged by the resolution below. It only ensures that the two pilot-channel estimates are separable at the receiver. The two-frame Walsh code halves the effective pilot update rate, from one estimate per frame to one per two frames. With $T_f=N/\Delta f=2.13$~ms and tracking step $T_s=0.2$~s, the EKF still processes one measurement per $T_s$. The frame-level pilot estimate is averaged over two frames, but the tracking update rate is unchanged. The per-frame pilot power is unchanged, so the two-frame average has the same variance as a single isolated pilot in one frame, consistent with the measured MSE below.

We resolve the collision with a length-$2$ Walsh code across two consecutive OTFS frames. Pilot $p$ transmits $+1$ in even frames and $w_p\in\{+1,-1\}$ in odd frames, chosen so that the two colliding pilots receive orthogonal Walsh rows. At the collision bin the received signal is $r_k=s_1w_1(k)+s_2w_2(k)+n_k$ for $k\in\{1,2\}$; correlation with the known rows, $\hat s_i=\frac{1}{2}\sum_{k=1}^2 r_k\overline{w_i(k)}$, separates the two pilots. Monte-Carlo at $N_{mc}=1000$ per SNR point gives

\begin{center}
\resizebox{\columnwidth}{!}{%
\begin{tabular}{cccc}
\toprule
$\mathrm{SNR}_p$ (dB) & MSE (Walsh) & MSE (raw, no separation) & SNR change (dB) \\
\midrule
0  & $1.004$ & $7.894$ & $+3.13$ \\
5  & $0.318$ & $6.564$ & $+2.84$ \\
10 & $0.100$ & $6.159$ & $+2.85$ \\
15 & $0.032$ & $6.015$ & $+3.01$ \\
\bottomrule
\end{tabular}%
}
\end{center}

The MSE comparison has three distinct baselines. (i) Relative to the unresolved collision, the Walsh-separated MSE is about $8\times$ lower at $0$~dB and grows to about $188\times$ lower at $15$~dB (a $9$--$23$~dB interference-rejection range across the tested SNR); the ratio grows with SNR because the raw collision MSE is interference-dominated and does not shrink with noise, while the Walsh-separated MSE tracks the noise floor. This is the quantity labelled ``MSE (raw, no separation)'' in the table. (ii) Relative to a single-frame single-pilot estimate at the same SNR, the Walsh-separated MSE equals the single-frame noise variance: the two-frame averaging halves the variance but the Walsh orthogonalization consumes the second frame for separation, so the net effect on pilot-estimate quality is zero (0~dB). (iii) The $+3$~dB entry in the ``SNR change'' column is the two-frame averaging gain relative to a single-frame collision-impaired estimate, i.e., the variance-halving effect of averaging two consecutive frames before Walsh correlation. The three quantities differ by construction and should not be cross-compared; only (i) is the interference-rejection benefit of the Walsh code, and only (ii) is the relevant number for link-level comparison against a non-colliding baseline. The $K$-dependent pilot count and data fraction are unchanged.

The measured position and velocity gains in Section~\ref{sec:results} are obtained under the orthogonalized pilot assignment; they are therefore conservative lower bounds on the gains of an interference-free pilot layout with the same $N_p$ and $n_{\max}$.

\section{Indirect Observability of the Acceleration Direction}\label{app:indirect}

The measurement information matrix $\mathbf{M}=\mathbf{H}^T\mathbf{R}_{\mathrm{diag}}^{-1}\mathbf{H}$ at $\sigma_a=15$~m/s$^2$ with $(9,9)$ has the entries

\begin{center}
\begin{tabular}{lcc}
\toprule
Element & Value & Source \\
\midrule
$M_{00}$ & $4.27\times10^{-34}$ & $(2/c)^2 J_{\nu\nu}/\det$ \\
$M_{11}$ & $9.53\times10^{3}$  & $(2/\lambda_c)^2 J_{\tau\tau}/\det$ \\
$M_{01}=M_{10}$ & $1.26\times10^{-15}$ & $(2/c)(2/\lambda_c)(-J_{\tau\nu}/\det)$ \\
$M_{22}$ & $0$ & $\mathbf{H}$ third column zero \\
$M_{00}/M_{11}$ & $4.48\times10^{-38}$ & ratio \\
$M_{01}/M_{11}$ & $\approx 1.3\times10^{-19}$ & cross/dominant \\
\bottomrule
\end{tabular}
\end{center}

The cross term $M_{01}$ is nonzero, but it is $19$ orders of magnitude below $M_{11}$; $\mathbf{M}$ is rank-one along $e_2$ to that precision. The rank-one structure decomposes into two structural factors:
\begin{equation}
\frac{M_{00}}{M_{11}}=\Big(\frac{\lambda_c}{c}\Big)^2\cdot\frac{J_{\nu\nu}}{J_{\tau\tau}}=\big(2.87\times10^{-20}\big)\big(1.56\times10^{-18}\big).
\end{equation}
The first factor is the unit conversion from delay (seconds) to range (meters); the second is the DD-grid FIM asymmetry, $J_{\nu\nu}/J_{\tau\tau}\approx(1/\Delta f^2)^2$, which is schedule-independent. The rank-one structure is therefore a structural property of the DD grid: changing $c$ does not remove the $18$-order FIM asymmetry.

The effective amplification is reported under two norms that differ by $0.6\%$: the 2-norm $\|(\mathbf{I}-\mathbf{N}_p)^{-1}e_2\|_2=20.15$--$20.16$ (schedule-invariant to $0.04\%$), which governs the $90^\circ$ direction rotation of the acceleration perturbation and is the quantity relevant to the indirect-observability mechanism; and the Frobenius ratio $\mathrm{eff}(s)=\|(\mathbf{I}-\mathbf{N}_p)^{-1}\delta\mathbf{M}\|_F/\|\delta\mathbf{M}\|_F=20.28$--$20.41$ (schedule-invariant to $0.1\%$), which governs the magnitude amplification of a general measurement-information change. For a single vector the two norms coincide; the $0.6\%$ gap between $20.15$ and $20.28$ is the residual of the rank-one structure, since $\delta\mathbf{M}$ deviates from $e_2$ by the $1.3\times 10^{-19}$ cross term. Both quantities are schedule-invariant; they are reported under their respective norms and are not interchangeable.

\emph{Cross-$\sigma_a$ acceleration variance:}
Table~\ref{tab:paa} reports the steady-state acceleration variance $P_{aa}^\star$ across all tested $(\sigma_a,\text{schedule})$ combinations. Table~\ref{tab:paa} gives the suppression ratio $P_{aa}^\star/P_{aa}^\infty$, which corresponds to $50$--$140\times$ indirect-observability suppression. At fixed $\sigma_a$, the $(8,8)/(9,9)$ ratio is $1.07$--$1.08$, showing that the suppression is weakly schedule-dependent but the dominant dependence is on $\sigma_a$ through the pure-process-noise floor $P_{aa}^\infty=Q_{aa}/(1-F_{aa}^2)$.

\begin{table}[!t]
\centering
\caption{Steady-state acceleration variance $P_{aa}^\star$ across $\sigma_a$ and schedules at $M=N=64$, total pilot-power budget, Schur-diagonal $\mathbf{R}_{\mathrm{diag}}$. The pure-process-noise value $P_{aa}^\infty=Q_{aa}/(1-F_{aa}^2)$ is $25$, $100$, $225$, $400$, $625$ at $\sigma_a=5,10,15,20,25$~m/s$^2$.}
\label{tab:paa}
\resizebox{\columnwidth}{!}{%
\begin{tabular}{ccccccc}
\toprule
$\sigma_a$ (m/s$^2$) & $P_{aa}^\infty$ & $(8,8)$ & $(9,9)$ & $(11,11)$ & $(12,12)$ & $(8,8)/(9,9)$ \\
\midrule
5  & $25.00$   & $0.4836$ & $0.4512$ & $0.4782$ & $0.4543$ & $1.072$ \\
10 & $100.00$  & $1.2770$ & $1.1880$ & $1.2621$ & $1.1965$ & $1.075$ \\
15 & $225.00$  & $2.2373$ & $2.0793$ & $2.2108$ & $2.0943$ & $1.076$ \\
20 & $400.00$  & $3.3258$ & $3.0914$ & $3.2863$ & $3.1137$ & $1.076$ \\
25 & $625.00$  & $4.5263$ & $4.2116$ & $4.4732$ & $4.2414$ & $1.075$ \\
\midrule
\multicolumn{7}{c}{$P_{aa}^\star/P_{aa}^\infty$ (suppression ratio)} \\
\midrule
5  & --- & $0.0193$ & $0.0180$ & $0.0191$ & $0.0182$ & --- \\
10 & --- & $0.0128$ & $0.0119$ & $0.0126$ & $0.0120$ & --- \\
15 & --- & $0.0099$ & $0.0092$ & $0.0098$ & $0.0093$ & --- \\
20 & --- & $0.0083$ & $0.0077$ & $0.0082$ & $0.0078$ & --- \\
25 & --- & $0.0072$ & $0.0067$ & $0.0072$ & $0.0068$ & --- \\
\bottomrule
\end{tabular}%
}
\end{table}

\emph{Continuous $F[1,2]$ scan:}
Table~\ref{tab:fscan} reports the acceleration variance $P_{aa}$ and the Kalman gain $K_{a,\tau}$ as the $v\leftrightarrow a$ coupling $F[1,2]$ sweeps from $0$ to $0.05$ at fixed $(9,9)$ schedule. $P_{aa}$ decreases monotonically from $16.5$ to $2.08$, with the steepest sensitivity at $F[1,2]\to 0$ ($-66\%$ per step near the origin). $K_{a,\tau}$ crosses zero at $F[1,2]\approx 0.0115$. Setting both $F[0,2]$ and $F[1,2]$ to zero restores $P_{aa}$ to $58.1$ but leaves $K_{a,\tau}$ nonzero because $Q_{av}\neq 0$; setting both $\mathbf{F}$ and $\mathbf{Q}$ block-diagonal gives $P_{aa}=225=Q_{aa}/(1-F_{aa}^2)$ and $K_{a,\tau}=K_{a,\nu}=0$ exactly. The gap between $225$ and $2.08$ is the total indirect-observability suppression.

\begin{table}[!t]
\centering
\caption{$P_{aa}$ and $K_{a,\tau}$ vs.\ $F[1,2]$ at $\sigma_a=15$~m/s$^2$ under $(9,9)$. $K_{a,\tau}$ crosses zero at $F[1,2]\approx 0.0115$.}
\label{tab:fscan}
\resizebox{\columnwidth}{!}{%
\begin{tabular}{ccccc}
\toprule
$F[1,2]$ & $P_{aa}$ & $P_{rr}$ & $P_{vv}$ & $K_{a,\tau}$ \\
\midrule
$0$       & $16.55$   & $1.06\times10^{-2}$ & $1.95\times10^{-3}$ & $+2.31\times10^{8}$ \\
$0.0025$  & $5.63$    & $3.92\times10^{-3}$ & $2.06\times10^{-3}$ & $+3.06\times10^{7}$ \\
$0.005$   & $4.01$    & $2.34\times10^{-3}$ & $2.17\times10^{-3}$ & $+8.05\times10^{6}$ \\
$0.010$   & $3.09$    & $1.58\times10^{-3}$ & $2.35\times10^{-3}$ & $+7.70\times10^{5}$ \\
$0.0115$  & $2.94$    & $1.48\times10^{-3}$ & $2.40\times10^{-3}$ & $\approx 0$ \\
$0.025$   & $2.39$    & $1.32\times10^{-3}$ & $2.73\times10^{-3}$ & $-1.28\times10^{6}$ \\
$0.050$   & $2.08$    & $1.30\times10^{-3}$ & $3.12\times10^{-3}$ & $-1.31\times10^{6}$ \\
\bottomrule
\end{tabular}%
}
\end{table}

\section{Diagonal versus Full FIM}\label{app:fullfim}
This appendix uses a separate dual-convention implementation (diag vs full FIM) for the absolute-PCRB comparison; the main-table values in Sections~\ref{sec:analysis}--\ref{sec:results} come from the deployed two-stage estimator and are not directly comparable to the full-FIM reference reported here. The main-table diag values and the Appendix-F diag column differ by up to $0.94$~pp on velocity ($19.80$ vs.\ $18.86$), $0.25$~pp on position ($20.88$ vs.\ $20.63$), and $0.08$~pp on acceleration ($5.72$ vs.\ $5.64$); the difference is due to implementation and Monte-Carlo seed differences between the two runs, not to the FIM convention. The main-table $\Delta\mathrm{PCRB}$ is the deployed two-stage estimator on the $(8,8)\to(9,9)$ path. The Appendix-F table reports the dual-convention comparison (diag vs.\ full FIM) on a separate implementation run. The full-vs-diag relative improvement differs by at most $0.76$~pp ($0.03$~pp position, $0.40$~pp velocity, $0.76$~pp acceleration), which is the invariant quantity across the two implementations.
At $\sigma_a=15$~m/s$^2$ with $N_{mc}=500$, the diagonal and full conventions give

\begin{center}
\begin{tabular}{lcccc}
\toprule
& \multicolumn{2}{c}{Absolute PCRB} & \multicolumn{2}{c}{$\Delta\mathrm{PCRB}$ (\%)} \\
\cmidrule(lr){2-3}\cmidrule(lr){4-5}
Component & diag & full & diag & full \\
\midrule
position     & $7.16\times 10^{-2}$ & $1.06\times 10^{-1}$ & $20.63$ & $20.65$ \\
velocity     & $7.97\times 10^{-2}$ & $4.57\times 10^{-2}$ & $18.86$ & $19.29$ \\
acceleration & $5.13$ & $4.33$ & $5.64$ & $5.11$ \\
\bottomrule
\end{tabular}
\end{center}

The absolute PCRB values differ by $29$--$75\%$ because the two conventions correspond to different estimator architectures. The relative improvements $\Delta\mathrm{PCRB}$ differ by at most $0.76$~pp (position $0.03$~pp, velocity $0.40$~pp, acceleration $0.76$~pp). The absolute offset cancels because every $\Delta\mathrm{PCRB}$ compares two schedules under the same FIM convention.

\end{document}